\documentclass[11pt,a4paper]{article}
\pdfoutput=1
\usepackage[english]{babel}
\usepackage{amsmath,amssymb,mathtools}
\IfFileExists{phvr7t.tfm}{}{%
  \DeclareFontFamily{OT1}{phv}{}%
  \DeclareFontShape{OT1}{phv}{m}{n}{<->ssub*cmss/m/n}{}%
  \DeclareFontShape{OT1}{phv}{m}{sl}{<->ssub*cmss/m/sl}{}%
  \DeclareFontShape{OT1}{phv}{m}{it}{<->ssub*cmss/m/sl}{}%
  \DeclareFontShape{OT1}{phv}{m}{sc}{<->ssub*cmss/m/n}{}%
  \DeclareFontShape{OT1}{phv}{b}{n}{<->ssub*cmss/bx/n}{}%
  \DeclareFontShape{OT1}{phv}{bx}{n}{<->ssub*cmss/bx/n}{}%
  \DeclareFontShape{OT1}{phv}{b}{sc}{<->ssub*cmss/bx/n}{}%
  \DeclareFontShape{OT1}{phv}{b}{it}{<->ssub*cmss/bx/n}{}}
\usepackage{jheppub}
\usepackage{slashed}
\usepackage{multirow}
\usepackage{booktabs}
\usepackage{xcolor}
\usepackage{graphicx}
\usepackage{hyperref}

\def\M{{\cal M}}
\def\I{{\cal I}}
\usepackage{etoolbox}
\AtBeginEnvironment{table}{\setlength{\abovecaptionskip}{0pt}\setlength{\belowcaptionskip}{8pt}}
\newcommand{\msbar}{\overline{\mathrm{MS}}}
\newcommand{\amflow}{{\sc AMFlow}}
\newcommand{\kira}{{\sc Kira}}
\newcommand{\form}{{\sc Form}}
\newcommand{\diagen}{{\sc DiaGen}}
\newcommand{\feynarts}{{\sc FeynArts}}

\newcommand{\bos}{{\rm bos}}
\newcommand{\fer}{{\rm fer}}
\newcommand{\fin}{{\rm fin}}

\newcommand{\pheaderline}{{\footnotesize\begin{tabular}{@{}r@{}}
HU-EP-26/41-RTG
\end{tabular}}}
\preprint{\hfill\pheaderline}

\title{Two-loop bosonic electroweak corrections and the complete double-virtual hard function for \texorpdfstring{$u\bar u\to\mu^+\mu^-$}{u ubar -> mu+ mu-}}

\author{Johann Usovitsch}
\affiliation{Institut f\"ur Physik, Humboldt-Universit\"at zu Berlin,\\ 10099 Berlin, Germany}
\emailAdd{jusovitsch@googlemail.com}

\abstract{
We present the two-loop virtual electroweak corrections without closed fermion loops, the so-called \emph{bosonic} corrections, to muon-pair production in up-quark--antiquark annihilation in the Standard Model.
Together with the fermionic corrections, which we recompute with the same tools, they complete the second-order virtual electroweak amplitude of this Drell--Yan channel.
We work in the complex-mass scheme with an $\msbar$ electric charge, keep the muon mass in all bosonic diagrams, and derive the bosonic two-loop counterterms, the second-order on-shell wave-function constants of a massless quark and a massive lepton, and the bosonic part of the second-order infrared subtraction operator.
The 11\,515 two-loop diagrams are reduced to 4\,774 master integrals, which we evaluate numerically with the auxiliary-mass-flow method.
At a benchmark phase-space point all poles cancel to a relative precision of $2.1\times10^{-8}$ or better.
Together with the square of the infrared-subtracted one-loop amplitude we obtain the bosonic part of the finite double-virtual hard function.
In closed third-generation fermion triangles with an internal photon, a $\gamma_5$ reading point next to the photon breaks the photon Ward identity.
Once our result is converted to the $Z$-mass definition of the published fermionic result, the whole remaining difference from it comes from this reading point.
With the consistent reading, confirmed in the 't~Hooft--Veltman--Breitenlohner--Maison scheme, and our own $Z$-mass definition, we give the complete double-virtual hard function at the benchmark point.
Most of the implementation and running was done by a coding agent based on a large language model under our direction.
We describe how we steered the agent and which of its errors our validation caught.
}


\begin{document}
\allowdisplaybreaks[4]
\maketitle
\flushbottom

\section{Introduction}
\label{sec:intro}

The steadily increasing experimental precision for lepton-pair production, a standard-candle process at hadron and lepton colliders~\cite{Drell:1970wh,ATLAS:2018gqq,Aaltonen:2018dxj,FCC:2025lpp}, requires on the theory side the evaluation of higher orders in the perturbative expansion.
In particular, the precision expected at the High-Luminosity LHC and at a future $e^+e^-$ collider calls for the complete next-to-next-to-leading order (NNLO) electroweak (EW) corrections~\cite{Armadillo:2026fer,Proceedings:2019vxr,Armadillo:2026mvp}.
The QCD corrections to Drell--Yan are known to NNLO~\cite{Hamberg:1990np,Anastasiou:2003ds,Melnikov:2006kv,Catani:2009sm} and N$^3$LO~\cite{Duhr:2020seh,Duhr:2021vwj}, and the NLO EW corrections to the neutral-current process were computed in Refs.~\cite{Baur:2001ze,Zykunov:2005tc,CarloniCalame:2007cd,Arbuzov:2007db,Dittmaier:2009cr}.
The second-order virtual EW amplitude naturally splits into two gauge-invariant classes.
The \emph{fermionic} class contains at least one closed fermion loop, either in the Feynman diagrams or in the counterterms, while the \emph{bosonic} class contains none.
The fermionic corrections to $u\bar u\to\mu^+\mu^-$ were computed in Ref.~\cite{Armadillo:2026fer}, and the infrared (IR) structure of the full second-order EW amplitude was worked out in Ref.~\cite{Armadillo:2025mfx}.

In this article we compute the bosonic class, which is the harder of the two classes.
There are two and a half times as many diagrams, many internal massive bosons, and IR-divergent two-loop topologies with up to two soft or collinear photons.
Furthermore, the one-loop bosonic amplitude is itself IR divergent, so that its products with the one-loop IR operator enter the subtraction at second order.
So far, second-order bosonic EW corrections have been computed only for a few processes and kinematic limits, see e.g.\ muon decay at zero momentum transfer~\cite{Freitas:2002ja,Awramik:2003ee,Awramik:2002vu}.
Complete two-loop EW corrections are known for the $Z$-pole pseudo-observables and $Z$-boson form factors~\cite{Dubovyk:2019szj}.
For $e^+e^-\to HZ$, Chen et al.~\cite{Chen:2022mre} computed the complete unrenormalized two-loop EW corrections, and Refs.~\cite{Freitas:2022hyp,Freitas:2023iyx} give the renormalized corrections with closed fermion loops.
At three loops, the leading fermionic EW corrections to the $Z$-pole observables and the $W$ mass~\cite{Chen:2020xzx,Chen:2020xot,Chen:2021krh} and the mixed EW--QCD corrections to the $W$-mass prediction from the muon lifetime~\cite{Dubovyk:2026nhx} have been computed.
The two-loop renormalization of the Standard Model was worked out in Refs.~\cite{Actis:2006ra,Actis:2006rb,Actis:2006rc} (see Ref.~\cite{Denner:2019vbn} for a review of EW corrections), and the treatment of unstable particles at the complex pole in Ref.~\cite{Passarino:2010qk}.
At high energies the EW Sudakov logarithms are known at two loops~\cite{Ciafaloni:1998xg,Jantzen:2005az,Denner:2006jr} and have been automated~\cite{Pagani:2021vyk,Denner:2024yut}.
For Drell--Yan, the mixed QCD--EW corrections have been computed for the neutral- and charged-current processes~\cite{Heller:2020owb,Armadillo:2022bgm,Bonciani:2021zzf,Buccioni:2022kgy,Buonocore:2021rxx,Behring:2020cqi,Armadillo:2024nwk} and in the resonance region~\cite{Dittmaier:2014qza,Dittmaier:2015rxo,Dittmaier:2024row}, with the master integrals of Refs.~\cite{Bonciani:2016ypc,Heller:2019gkq,Hasan:2020vwn,Long:2021fdc}.
In addition, two-loop QED amplitudes for four-fermion scattering with massive leptons are known~\cite{Bonciani:2021okt,Delto:2023kqv,Becher:2007cu,Mastrolia:2017pfy,Broggio:2022htr}, and fermionic two-loop EW corrections to Drell--Yan were also studied in Ref.~\cite{Freitas:2025vax}.

Recently, large language models (LLMs) have been used to carry out complete calculations in theoretical physics.
In Refs.~\cite{Schwartz:2026cpar,Schwartz:2026vibe} an LLM agent performed a resummation calculation from start to finish under the supervision of an expert, and the results were checked by the expert and by cross-checks between models.
Ref.~\cite{Schwartz:2026bootloops} combines an agent with a harness for exact calculations.

In this work we use an LLM agent in a complementary way: the agent does not produce physics numbers itself.
Every algebraic and numerical step is carried out by established deterministic programs, i.e.\ \diagen{}~\cite{DiaGen}, \form{}~\cite{Vermaseren:2000nd,Kuipers:2012rf,Ruijl:2017dtg}, \kira{}~\cite{Maierhofer:2017gsa,Maierhofer:2018gpa,Klappert:2020nbg,Lange:2025fba} in its development version~4~\cite{Driesse:2026kira4} with {\sc FireFly}~\cite{Klappert:2019emp,Klappert:2020aqs}, and \amflow{}~\cite{Liu:2022chg,Huang:2026rjb}.
The agent writes the interfaces between these programs, runs them and keeps the record.
A result is accepted through tests that follow from the physics, e.g.\ the cancellation of all poles, gauge independence and renormalization-group constraints, with acceptance criteria fixed before each run.
Most of the errors of the agent that we recorded were caught in this way, the others by independent implementations, monitoring or inspection, see Sec.~\ref{sec:llm}.
The main contribution of the agent was to connect deterministic tools, which were not designed to work together, into one chain, and to run this chain at the scale of the present calculation, i.e.\ 11\,515 two-loop diagrams and 4\,774 master integrals.

Our main results are:
\begin{itemize}
\item the complete set of second-order bosonic counterterms in the complex-mass scheme (CMS)~\cite{Denner:2005fg,Denner:1999gp,Denner:2006ic,Denner:2014zga}, i.e.\ the two-loop $W$ and $Z$ mass counterterms, the two-loop $\msbar$ charge, and the two-loop on-shell wave-function (WF) constants of a massless quark and a massive lepton,
\item the bosonic part of the second-order IR subtraction operator for a massive final state~\cite{Catani:1998bh,Becher:2009qa,Becher:2009kw,Ferroglia:2009ii}, including the decoupling of the $W$-boson loop from the $\msbar$ charge,
\item the renormalized and IR-subtracted interference $\langle\M^{(0,0)}|\M^{(0,2),\fin}_\bos\rangle$ at the benchmark point of Ref.~\cite{Armadillo:2026fer}, with all poles canceling numerically,
\item the square of the IR-subtracted one-loop amplitude, $\langle\M^{(0,1),\fin}|\M^{(0,1),\fin}\rangle$, split into its bosonic, mixed and fermionic parts, and the bosonic part of the finite double-virtual hard function $H^{(2)}$,
\item a test of the $\gamma_5$ reading point in the Kreimer scheme~\cite{Kreimer:1989ke,Korner:1991sx,Kreimer:1993bh}, which shows that moving it along the open quark and muon lines leaves the amplitude unchanged exactly,
\item a recomputation of the fermionic class with the same chain, the identification of the consistent $\gamma_5$ reading point in closed fermion triangles through the photon Ward identity, which explains the whole remaining difference from Ref.~\cite{Armadillo:2026fer} once our result is converted to its $Z$-mass definition, and the complete hard function $H^{(2)}$ at the benchmark point in our own $Z$-mass definition,
\item a layered set of internal tests, from exact tree-level gauge independence to a diagram-by-diagram test of soft-photon factorization, which we use to validate the calculation, and
\item a record of how an LLM coding agent, which did most of the implementation and running, was steered, and of the errors of the agent that the tests caught.
\end{itemize}
Note that we keep the muon mass in every diagram of the bosonic class, while in the fermionic class we follow the convention of Ref.~\cite{Armadillo:2026fer}, see Sec.~\ref{sec:fermionic}.
The pole cancellation of the bosonic class is therefore exact up to numerical precision, and not only up to ${\cal O}(m_\mu^2/\mu_W^2)$.

This article is organized as follows.
In Sec.~\ref{sec:setup} we define the process, the perturbative expansion and the bosonic class.
In Sec.~\ref{sec:rules} we describe the Feynman rules and the generation of the counterterms.
The UV renormalization is discussed in Sec.~\ref{sec:uv} and the IR subtraction in Sec.~\ref{sec:ir}.
In Sec.~\ref{sec:algebra} we describe the computational set-up, i.e.\ the diagrams and the Dirac algebra, the reduction and the master integrals.
The results for the two-loop interference are presented in Sec.~\ref{sec:results}, the one-loop squared and the bosonic hard function in Sec.~\ref{sec:oneloopsq}, and the fermionic class, the $\gamma_5$ reading point in closed loops and the complete hard function in Sec.~\ref{sec:fermionic}.
Section~\ref{sec:checks} describes the internal tests, and in Sec.~\ref{sec:llm} we describe how the LLM agent was steered.
We conclude in Sec.~\ref{sec:conclusions}.
Numerical values of the counterterms are listed in App.~\ref{app:ct}.

\section{Process and definition of the bosonic corrections}
\label{sec:setup}

We consider
\begin{equation}
u(p_1)+\bar u(p_2)\to\mu^-(p_3)+\mu^+(p_4),\qquad p_1^2=p_2^2=0,\quad p_3^2=p_4^2=m_\mu^2,
\end{equation}
with $s=(p_1+p_2)^2$, $t=(p_1-p_3)^2$, $u=(p_2-p_3)^2$ and $s+t+u=2m_\mu^2$, so that $t$ is defined with the $\mu^-$ momentum.
Note that Ref.~\cite{Armadillo:2026fer} labels the final state as $\mu^+(p_3)\mu^-(p_4)$. With our assignment we reproduce its benchmark numbers.
At tree level the process proceeds through $s$-channel photon and $Z$ exchange.
As in Ref.~\cite{Armadillo:2026fer}, the renormalized amplitude is expanded in the renormalized coupling,
\begin{equation}
|\M\rangle=4\pi\alpha\sum_{j\ge0}\Big(\frac{\alpha}{4\pi}\Big)^j|\M^{(0,j)}\rangle ,
\end{equation}
where the superscript $(0,j)$ denotes the order $\alpha_s^0(\alpha/4\pi)^j$, and we present the interference $\langle\M^{(0,0)}|\M^{(0,2)}\rangle$ in units of $\alpha^4=(4\pi\alpha)^2(\alpha/4\pi)^2$, i.e.\ the contribution to the squared amplitude is $\alpha^4$ times the quoted number.
All second-order numbers in this article, i.e.\ interferences, one-loop squares and $H^{(2)}$, are given in these units.
Here and below $\langle A|B\rangle=\tfrac1{12}\sum_{\rm spins,\,colors}A^*B$, the normalization of Ref.~\cite{Armadillo:2026fer}.
Because the quark colors always form a singlet, this is the spin average of the color-stripped amplitudes.
It is $N_c=3$ times the usual average over the spins and colors of the incoming quarks, $\tfrac1{4N_c^2}\sum_{\rm spins,\,colors}$, so that absolute numbers must be divided by $3$ for a comparison with codes that use that average.
We expand the IR-finite hard function ${\cal H}$, obtained from the squared amplitude with the subtraction operators of Sec.~\ref{sec:ir},
\begin{align}
{\cal H}&=(4\pi\alpha)^2\Big[H^{(0)}+\frac{\alpha}{4\pi}H^{(1)}+\Big(\frac{\alpha}{4\pi}\Big)^2H^{(2)}+\dots\Big],\label{eq:Hexp}\\
H^{(0)}&=\langle\M^{(0,0)}|\M^{(0,0)}\rangle,\qquad H^{(1)}=2\,{\rm Re}\langle\M^{(0,0)}|\M^{(0,1),\fin}\rangle ,\nonumber
\end{align}
with $H^{(2)}$ given in Eq.~\eqref{eq:H2} below.
The interferences $\langle\M^{(0,0)}|\M^{(0,j)}\rangle$ are complex in the CMS, and only their real parts enter $H^{(j)}$.
The Born amplitude in the interference is the $d$-dimensional tree amplitude with the muon mass kept, and with conjugated couplings and propagators.
Dimensional regularization~\cite{tHooft:1972tcz,Bollini:1972ui} is used with $d=4-2\epsilon$.
The factor $S_\epsilon=(4\pi e^{-\gamma_E})^\epsilon$ is kept per loop.
Furthermore, the CKM matrix is set to the identity.

The second-order amplitude splits as
\begin{equation}
|\M^{(0,2)}\rangle=|\M^{(0,2)}_\fer\rangle+|\M^{(0,2)}_\bos\rangle .
\end{equation}
$|\M^{(0,2)}_\bos\rangle$ collects every contribution in which \emph{every} factor is bosonic:
\begin{itemize}
\item two-loop diagrams without closed fermion loops,
\item one-loop diagrams without closed fermion loops with one insertion of a one-loop counterterm, where the counterterm is evaluated from bosonic self-energies,
\item tree diagrams with second-order counterterms: the purely bosonic part of the genuine two-loop counterterms, and products of two bosonic one-loop counterterms, and
\item the external WF renormalization, bosonic at first and second order.
\end{itemize}
Mixed products, such as a bosonic one-loop diagram times a fermionic counterterm or a fermionic one-loop counterterm times a bosonic one, belong to $|\M^{(0,2)}_\fer\rangle$, in agreement with Ref.~\cite{Armadillo:2026fer}.
For the products of two one-loop counterterms the split reads
\begin{equation}
\delta_i\delta_j\Big|_\fer=\delta_i\delta_j-\delta_{i,b}\,\delta_{j,b},\qquad \delta_i\delta_j\Big|_\bos=\delta_{i,b}\,\delta_{j,b},
\end{equation}
where $\delta=\delta_f+\delta_b$ is the sum of the fermionic and bosonic one-loop parts.
With this split the sum of the two classes is the complete second-order amplitude, and each class is separately UV finite after renormalization and IR finite after the corresponding part of the subtraction.

\begin{figure}[t]
\centering
\begin{minipage}[b]{0.48\textwidth}\centering\includegraphics{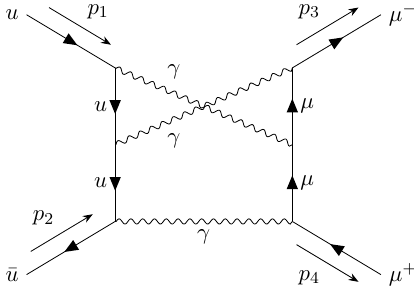}\\[1mm](a)\end{minipage}\hfill
\begin{minipage}[b]{0.48\textwidth}\centering\includegraphics{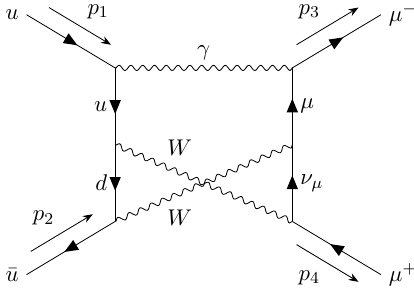}\\[1mm](b)\end{minipage}\\[4mm]
\begin{minipage}[b]{0.48\textwidth}\centering\includegraphics{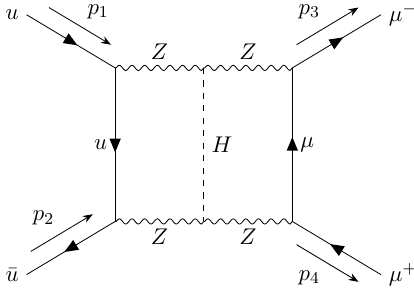}\\[1mm](c)\end{minipage}\hfill
\begin{minipage}[b]{0.48\textwidth}\centering\includegraphics{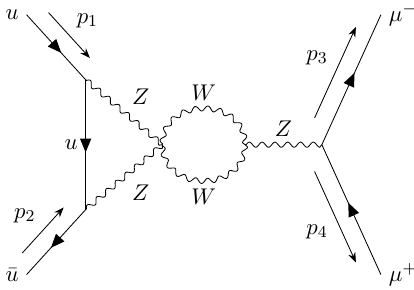}\\[1mm](d)\end{minipage}
\caption{Sample bare bosonic two-loop diagrams, drawn from the \diagen{} output of the production run: (a) three photons exchanged between the quark and the muon line, in crossed order, (b) a $W^+W^-$ box with an additional photon exchange, (c) two $Z$ bosons from each line, joined by a Higgs propagator between two $ZZH$ vertices, (d) a $ZZ$ pair from the quark line annihilating through a $W$ loop into the $s$-channel $Z$.}
\label{fig:diagrams}
\end{figure}

We write the UV-renormalized bosonic interference, the first of the three terms $R_{i,b}$ of the IR subtraction in Sec.~\ref{sec:results}, as
\begin{equation}
R_{1,b}\equiv\langle\M^{(0,0)}|\M^{(0,2)}_\bos\rangle
={\cal N}\big(\text{bare}+{\rm ct}_1+w+w_{\rm ct}+{\rm ct}_2+{\rm wf}_2\big),
\label{eq:pieces}
\end{equation}
where the pieces are computed in the units of App.~\ref{app:ct}, with $(4\pi)^{-2+\epsilon}$ per loop and summed over spins and colors, ${\cal N}=(16\pi^2)^2/12$ converts them to $\langle\cdot|\cdot\rangle$ in units of $\alpha^4$, and
\begin{description}
\item[bare:] two-loop diagrams without closed fermion loops (11\,515 diagrams, examples in Fig.~\ref{fig:diagrams}),
\item[${\rm ct}_1$:] one-loop bosonic diagrams with one counterterm vertex or propagator insertion, times the bosonic one-loop counterterms $\delta Z_e$, $\delta\mu_Z^2$, $\delta\mu_W^2$, $\delta\mu_H^2$, $\delta t$, $\delta m_f$,
\item[$w$:] one-loop bosonic diagrams times the bosonic one-loop external WF constants $\delta Z^{(1)}_{u_{L,R}}$, $\delta Z^{(1)}_{\mu_{L,R}}$,
\item[$w_{\rm ct}$:] tree diagrams with one first-order counterterm vertex times bosonic external WF constants,
\item[${\rm ct}_2$:] second-order counterterm trees with $\delta Z_e^{(2)}$, $\delta\mu_Z^{2\,(2)}$, $\delta\mu_W^{2\,(2)}$ and the products of two bosonic one-loop counterterms, and
\item[${\rm wf}_2$:] second-order external WF, including the products of first-order constants on the two fermion lines.
\end{description}

\subsection{The double-virtual hard function}
At ${\cal O}(\alpha^2)$ relative to the Born cross section, the double-virtual part of the physical squared amplitude, before IR subtraction, consists of the two-loop interference and of the square of the one-loop amplitude,
\begin{equation}
\frac{\overline{|\M|^2}}{(4\pi\alpha)^2}\bigg|_{(\alpha/4\pi)^2}=2\,{\rm Re}\langle\M^{(0,0)}|\M^{(0,2)}\rangle+\langle\M^{(0,1)}|\M^{(0,1)}\rangle ,
\end{equation}
where $|_{(\alpha/4\pi)^2}$ denotes the coefficient of $(\alpha/4\pi)^2$.
The square of the one-loop amplitude is needed for the IR poles of the double-virtual, real-virtual and double-real contributions to cancel.
Its leading pole is of order $\epsilon^{-4}$ (Sec.~\ref{sec:oneloopsq}).
After IR subtraction (Sec.~\ref{sec:ir}) we define the finite second-order coefficient of ${\cal H}$,
\begin{equation}
H^{(2)}=2\,{\rm Re}\langle\M^{(0,0)}|\M^{(0,2),\fin}\rangle+\langle\M^{(0,1),\fin}|\M^{(0,1),\fin}\rangle .
\label{eq:H2}
\end{equation}
With $\M^{(0,1),\fin}=F_b+F_f$ split into its bosonic and fermionic parts, $\langle F_b|F_b\rangle$ belongs to the bosonic class, while $2\,{\rm Re}\langle F_b|F_f\rangle$ and $\langle F_f|F_f\rangle$ contain a closed fermion loop and belong to the fermionic class. Since the one-loop IR operator has no fermionic part (Sec.~\ref{sec:ir}), the fermionic one-loop amplitude is IR finite and $F_f=\M^{(0,1)}_\fer$.

\section{Feynman rules and counterterm generation}
\label{sec:rules}

\subsection{Model}
The Feynman rules are derived from the {\tt SM.mod} model of \feynarts~3.12~\cite{Hahn:2000kx} and converted to the input format of the diagram generator \diagen{}.
Here $\mu_V^2=M_V^2-iM_V\Gamma_V$ ($V=W,Z$) are the complex gauge-boson masses of the complex-mass scheme, $c_W^2=\mu_W^2/\mu_Z^2$, $s_W^2=1-c_W^2$, and $G_0$, $G^\pm$ are the Goldstone fields.
We use the conventional linear $R_\xi$ gauge fixing~\cite{Fujikawa:1972fe} in the \feynarts{} phase conventions,
\begin{equation}
F_A=\partial\cdot A,\quad F_Z=\partial\cdot Z-\xi_Z\mu_ZG_0,\quad F_\pm=\partial\cdot W^\pm\mp i\xi_W\mu_WG^\pm,
\end{equation}
with the gauge-fixing Lagrangian $-F_A^2/(2\xi_A)-F_Z^2/(2\xi_Z)-F_+F_-/\xi_W$.
The Faddeev--Popov~\cite{Faddeev:1967fc} scalar--ghost vertices carry the $\xi$ of the antighost.
The production calculation uses $\xi_A=\xi_W=\xi_Z=1$, while the same rules at other values of $\xi$ are used for the gauge tests of Sec.~\ref{sec:checks}.
In the latter case the massive vector propagator is split into a transverse and a longitudinal term,
\begin{equation}
\frac{-g_{\mu\nu}+q_\mu q_\nu/\mu_V^2}{q^2-\mu_V^2}-\frac{q_\mu q_\nu}{\mu_V^2\,(q^2-\xi_V\mu_V^2)}.
\end{equation}
Goldstone bosons and massive ghosts have the squared masses $\xi_V\mu_V^2$.

\subsection{Counterterms}
The independent parameters are $e$, $\mu_W^2$, $\mu_Z^2$, $\mu_H^2$, the massive fermion masses and the tadpole $t$, which is renormalized to $t=0$ by the counterterm $\delta t$.
For every vertex $C(\lambda)$, which depends on the parameters $\lambda_i$, the counterterm vertices follow by differentiation~\cite{Denner:1991kt},
\begin{equation}
C_1=\sum_i\delta\lambda_{i,1}\,\partial_iC,\qquad C_2=\sum_i\delta\lambda_{i,2}\,\partial_iC+\frac12\sum_{ij}\delta\lambda_{i,1}\delta\lambda_{j,1}\,\partial_i\partial_jC .
\end{equation}
The two-point insertions follow from the inverse propagators: $+\delta\mu_V^2g_{\mu\nu}$ for $Z$ and $W$, $-\xi_V\delta\mu_V^2$ plus the tadpole term for the Goldstones, $-\xi_V\delta\mu_V^2$ for the ghosts, $-\delta\mu_H^2$ for the Higgs and $-\delta m_f$ for fermions.
The gauge parameters are not renormalized.
There is no internal field renormalization.

\section{Ultraviolet renormalization}
\label{sec:uv}

\subsection{Scheme}
We use the input scheme $(\alpha_{\msbar},\mu_W,\mu_Z,\mu_H)$ of Ref.~\cite{Armadillo:2026fer}.
The gauge-boson masses are renormalized in the CMS, with the complex $\mu_V^2$ and $c_W$ of Sec.~\ref{sec:rules}.
The electric charge is renormalized in the $\msbar$ scheme at $\mu_R=M_Z$, and fermion masses and external fields on shell.
Unlike Ref.~\cite{Armadillo:2026fer}, we quantize in the conventional $R_\xi$ gauge of Sec.~\ref{sec:rules} and not in the background-field gauge~\cite{Denner:1994xt}.
Tadpoles are treated in the parameter-renormalized tadpole scheme (PRTS)~\cite{Denner:2019vbn}, where the tadpole counterterm cancels the tadpole $T$, $\delta t=-T$, and not in the gauge-independent Fleischer--Jegerlehner tadpole scheme~\cite{Fleischer:1980ub,Denner:2016etu}.
In this scheme the mass counterterms are gauge dependent~\cite{Dittmaier:2022maf,Gambino:1999ai}, while combinations such as $\delta c_W^2/c_W^2$ (Sec.~\ref{sec:checks}) and the amplitude are gauge independent.

\subsection{One-loop bosonic counterterms}
The bosonic one-loop tadpole is
\begin{align}
T_b=\frac{e}{2s_W\mu_W\,16\pi^2}\Big[&\tfrac32 \mu_H^2A_0(\mu_H^2)+\mu_H^2A_0(\xi_W\mu_W^2)+\tfrac12\mu_H^2A_0(\xi_Z\mu_Z^2)\nonumber\\
&+2(d-1)\mu_W^2A_0(\mu_W^2)+(d-1)\mu_Z^2A_0(\mu_Z^2)\Big],
\label{eq:tadpole}
\end{align}
with the complex masses $\mu_V^2$, complex $s_W$ and the one-loop scalar functions of Refs.~\cite{tHooft:1978jhc,Passarino:1978jh}.
The contributing loops are those of $H$, $G_0$, $G^\pm$, $W$, $Z$ and the ghosts.
The $\xi$-dependence of the $W$ and $Z$ loops cancels against the ghost loops, and only the Goldstone loops keep $A_0(\xi M^2)$.
At $\xi=1$ Eq.~\eqref{eq:tadpole} agrees with Ref.~\cite{Denner:1991kt}.
With the same Feynman rules, the fermion loop reproduces the fermionic tadpole of Ref.~\cite{Armadillo:2026fer} exactly.
Note that the tadpole enters the bosonic class only through one-loop counterterm diagrams without fermion loops.
The second-order tadpole $\delta t^{(2)}$ only enters scalar counterterms, which do not contribute to this process at second order, because the Born amplitude has no Higgs or Goldstone exchange between massless quarks.

All other one-loop counterterms follow the standard on-shell definitions~\cite{Denner:1991kt} evaluated with complex masses.
With the chirality projectors $\omega_\pm=(1\pm\gamma_5)/2$ and $\Gamma=\slashed p\omega_-(1+\Sigma_L)+\slashed p\omega_+(1+\Sigma_R)-m(1+\delta m/m-\Sigma_S)$ for the fermions,
\begin{align}
\delta\mu_V^2&=\Sigma_T^{VV}(\mu_V^2)\ \ (V=W,Z),\qquad \delta\mu_H^2=\Sigma^H(\mu_H^2),\nonumber\\
\delta m&=\tfrac m2\big(\Sigma_L+\Sigma_R+2\Sigma_S\big)(m^2),\nonumber\\
\delta Z_{e}&=\Big[\tfrac12\Sigma'_{AA}(0)-\tfrac{s_W}{c_W}\tfrac{\Sigma_{AZ}(0)}{\mu_Z^2}\Big]_{\rm pole},\nonumber\\
\delta Z_{\mu,L/R}&=-\Sigma_{L/R}(m_\mu^2)-m_\mu^2\big(\Sigma'_L+\Sigma'_R+2\Sigma'_S\big)(m_\mu^2),\qquad \delta Z_{u,L/R}=-\Sigma_{L/R}(0).
\end{align}
Here $\Sigma_T$ is the transverse part of a gauge-boson self-energy. The $W$ and $Z$ self-energies are evaluated at the complex pole on the second Riemann sheet~\cite{Sirlin:1991fd,Stuart:1991xk,Passarino:2010qk}.
Feynman integrals with such complex masses and complex external invariants can be evaluated with {\sc SeaSyde}~\cite{Armadillo:2022ugh}, which was developed for this purpose, while we use \amflow{} (Sec.~\ref{sec:masters}).
The quark self-energy at $p^2=0$ is obtained by expanding the integrand around $p=0$, which turns it into vacuum integrals~\cite{Davydychev:1992mt}.
The pole part of the charge counterterm is $S_\epsilon b_{0,b}/(32\pi^2\epsilon)$ with $b_{0,b}=-7$.
The numerical values are given in Tab.~\ref{tab:ct1}.

\subsection{Two-loop bosonic counterterms}

The $\msbar$ charge counterterm follows from the two-loop gauge $\beta$ functions~\cite{Machacek:1983tz,Mihaila:2012pz}, converted with $g_1^2=\tfrac53g'^2$ into $\beta(1/e^2)=\beta(1/g^2)+\beta(1/g'^2)$:
\begin{equation}
\delta Z_{e,b}^{(2)}=\frac{S_\epsilon^2}{(16\pi^2)^2}\Big[\frac38\frac{b_{0,b}^2}{\epsilon^2}+\frac{b_{1,b}}{4\epsilon}\Big],\qquad
b_{0,b}=-7,\quad b_{1,b}=\frac1{c_W^2}-\frac{125}{3s_W^2}.
\end{equation}
The coefficient $b_{1,b}$ collects the gauge and Higgs parts and agrees with the two-loop bosonic terms of Ref.~\cite{Mihaila:2012pz}.

For the $W$ and $Z$ bosons, the renormalized mass in the CMS is the complex pole (for two-loop gauge-boson mass counterterms see also Refs.~\cite{Freitas:2002ja,Awramik:2002vu,Jegerlehner:2002em}), so
\begin{equation}
\delta\mu_V^{2\,(2)}=\Sigma_T^{VV,(2)}(\mu_V^2)-\delta_{VZ}\,\frac{\big[\Sigma_T^{AZ,(1)}(\mu_Z^2)\big]^2}{\mu_Z^2},
\end{equation}
where $\Sigma^{(2)}$ includes the two-loop 1PI diagrams and the one-loop diagrams with one-loop counterterm insertions, including $\delta t^{(1)}$.
The bosonic part keeps the bosonic two-loop diagrams, the bosonic one-loop diagrams times bosonic counterterms, and $(\Sigma_b^{AZ})^2$.
Ref.~\cite{Armadillo:2026fer} renormalizes the background fields and therefore has explicit terms $-\delta\mu_V^{2\,(1)}\delta Z_V^{(1)}$ with $\delta Z_V=-\Sigma_T^{VV\prime}(\mu_V^2)$ in $\delta\mu_V^{2\,(2)}$.
These terms cancel against the WF insertions inside its $\Sigma^{(2)}$, so that $\delta\mu_W^{2\,(2)}$ is the same.
For the $Z$ the definitions differ in the $\gamma Z$-mixing term: Ref.~\cite{Armadillo:2026fer} fixes $\delta Z_{AZ}$ by the background-field Ward identity and imposes $\hat\Gamma_{ZZ}(\mu_Z^2)=0$, which gives $\delta\mu_Z^{2\,(2)}$ plus $\hat\Sigma_{AZ}(\mu_Z^2)^2/\mu_Z^2$ (hats denote renormalized background-field quantities) relative to the pole of the $\gamma Z$ system used here.
This finite difference of convention moves $\langle\M^{(0,0)}|\M^{(0,2),\fin}_\bos\rangle$ by $-31.49-89.48\,i$ (for the fermionic class see Sec.~\ref{sec:fermionic}). We quote all results for the pole definition.

For the external fields, with no internal field renormalization, $Z=1+\delta Z^{(1)}+Z^{(2)}+\dots$ is the inverse residue expanded to second order, as for the on-shell field renormalization of QED and QCD~\cite{Broadhurst:1991fy,Melnikov:2000zc} and, with chiral fermions, of the SM~\cite{Butenschoen:2007hz}.
We find
\begin{align}
\text{massless }u:&\quad Z^{(2)}_{L,R}=-\Sigma^{(2)}_{L,R}(0)+\big(\delta Z^{(1)}_{L,R}\big)^2,\\
\text{muon}:&\quad Z^{(2)}_L=-\Sigma_L^{(2)}-X^{(2)}+\Sigma_L^2+X_1^2+\Sigma_LX_1,
\end{align}
and the same for $L\leftrightarrow R$.
These follow from $Z_L=1/[A_L(1+X)]$ with $A_{L,R}=1+\Sigma_{L,R}$, $X=m^2(\Sigma'_L/A_L+\Sigma'_R/A_R+2\Sigma'_S/B)$ and $B=\sqrt{A_LA_R}$ at $p^2=m_\mu^2$.
With $O=p\cdot\partial_p$,
\begin{align}
X_1&=\tfrac12\big(O\Sigma_L+O\Sigma_R+2O\Sigma_S\big)^{(1)},\nonumber\\
X^{(2)}&=\tfrac12\big(O\Sigma_L+O\Sigma_R+2O\Sigma_S\big)^{(2)}-\tfrac12\big[O\Sigma_L\Sigma_L+O\Sigma_R\Sigma_R+O\Sigma_S(\Sigma_L+\Sigma_R)\big].
\end{align}
We attach $\sqrt Z=1+\tfrac12\delta Z^{(1)}+\tfrac12\delta Z^{(2)}$ to each external leg, so that $\delta Z^{(2)}=Z^{(2)}-\tfrac14(\delta Z^{(1)})^2$, and include the products of first-order constants on the two fermion lines.

For spinor strings with an even number of Dirac matrices, which on the muon line contribute at relative order $m_\mu^2/s$, the two ends have opposite chirality and the line carries $\tfrac12(\delta Z_L+\delta Z_R)$ instead of $\delta Z_L$ or $\delta Z_R$.

\section{Infrared subtraction}
\label{sec:ir}

The IR poles of amplitudes with massless and massive external particles are known to two loops~\cite{Catani:1998bh,Becher:2009qa,Becher:2009kw,Mitov:2006xs,Ferroglia:2009ii}.
We follow Refs.~\cite{Armadillo:2025mfx,Armadillo:2026fer} and define the finite remainder
\begin{align}
|\M^{(0,1),\fin}_\bos\rangle&=|\M^{(0,1)}_\bos\rangle-\I^{(0,1)}|\M^{(0,0)}\rangle,\\
|\M^{(0,2),\fin}_\bos\rangle&=|\M^{(0,2)}_\bos\rangle-\I^{(0,2)}_\bos|\M^{(0,0)}\rangle-\I^{(0,1)}|\M^{(0,1),\fin}_\bos\rangle .
\label{eq:subtracted}
\end{align}
The one-loop operator reads
\begin{equation}
\frac{\I^{(0,1)}}{S_\epsilon}=\frac{\Gamma'_0}{4\epsilon^2}+\frac{\Gamma_0}{2\epsilon},\qquad \Gamma'_0=-\frac{32}{9},
\end{equation}
\begin{equation}
\Gamma_0=-\frac{20}{3}-\frac{16}{9}\Big(\log\frac{\mu_R^2}{s}+i\pi\Big)+4(\beta-i\pi)\coth\beta+\frac{16}{3}\log\frac{m_\mu^2-u}{m_\mu^2-t},\quad \cosh\beta=\frac{s/2-m_\mu^2}{m_\mu^2},
\end{equation}
where $\beta$ is the cusp angle between the outgoing muons, i.e.\ $\beta=\log[(1+v)/(1-v)]$ with $v=\sqrt{1-4m_\mu^2/s}$.
The IR scale is set equal to the renormalization scale, $\mu_{\rm IR}=\mu_R$.
The bosonic two-loop operator is the full operator of Ref.~\cite{Armadillo:2025mfx} minus its fermionic part.
By abelian exponentiation~\cite{Yennie:1961ad} it reads
\begin{equation}
\frac{\I^{(0,2)}_\bos}{S_\epsilon^2}=\frac12\Big(\frac{\I^{(0,1)}}{S_\epsilon}\Big)^2+\frac{\Gamma_{1,b}}{4\epsilon}
+\frac{\Gamma'_0\,\delta_W^{(0)}}{4\epsilon^2}+\frac{1}{\epsilon}\Big(\frac{\Gamma'_0\,\delta_W^{(1)}}{4}+\frac{\Gamma_0\,\delta_W^{(0)}}{2}\Big).
\label{eq:I02bos}
\end{equation}
Here
\begin{equation}
\Gamma_{1,b}=\sum_{i=u,\bar u}Q_i^4\Big(-\frac32+2\pi^2-24\zeta_3\Big),\qquad Q_u=Q_{\bar u}=\tfrac23,
\end{equation}
is the abelian ($C_F^2$) term of the two-loop massless-quark anomalous dimension~\cite{Becher:2009cu,Becher:2009kw}.
The QED cusp and heavy-lepton anomalous dimensions~\cite{Korchemsky:1987wg,Becher:2009kw} have no purely bosonic two-loop term.

The last two terms of Eq.~\eqref{eq:I02bos} come from $W$ decoupling~\cite{Appelquist:1974tg}.
The operator of Ref.~\cite{Armadillo:2025mfx} belongs to the low-energy QED theory, which has no $W$ boson, while our $\msbar$ charge counterterm contains the $W$ loop ($b_{0,b}=-7$).
As for the heavy fermions in $\I^{(0,2)}_\fer$, the mismatch is
\begin{align}
\delta_W&=-2\big(\delta Z_e^{\rm OS}-\delta Z_e^{\msbar}\big)_\bos
=\frac{7}{\epsilon}\Big[\Big(1+\frac{2\epsilon}{21}\Big)e^{\gamma_E\epsilon}\Gamma(1+\epsilon)\Big(\frac{\mu_R^2}{\mu_W^2}\Big)^\epsilon-1\Big]\nonumber\\
&=\underbrace{7L_W+\tfrac23}_{\delta_W^{(0)}}+\epsilon\underbrace{\Big[\tfrac72(L_W^2+\zeta_2)+\tfrac23L_W\Big]}_{\delta_W^{(1)}}+{\cal O}(\epsilon^2),\qquad L_W=\log\frac{\mu_R^2}{\mu_W^2}.
\label{eq:deltaW}
\end{align}
As in the fermionic case, we keep only the pole part of $\I^{(0,1)}\delta_W$.
The finite terms $\Gamma_0\delta_W^{(1)}/2$ and $\Gamma'_0\delta_W^{(2)}/4$, with $\delta_W^{(2)}$ the ${\cal O}(\epsilon^2)$ coefficient of $\delta_W$, are a convention of the finite remainder and are left out.

\section{Computational set-up}
\label{sec:algebra}

\subsection{Diagrams and Dirac algebra}

The bare bosonic two-loop amplitude is generated by \diagen{} without closed fermion loops and tadpoles and with the full muon mass.
It consists of 11\,515 diagrams.
The one-loop counterterm amplitudes and the self-energies are generated in the same way.

We project the diagrams onto the Born amplitude in \form{}, summing over spins and colors.
For $\gamma_5$ we use the Kreimer scheme: $\gamma_5$ anticommutes, and each trace is read from a fixed reading point, where $\gamma_5$ is replaced by an explicit four-dimensional Levi-Civita tensor, as in Refs.~\cite{Heller:2020owb,Armadillo:2026fer}. For reviews of $\gamma_5$ schemes see Refs.~\cite{Jegerlehner:2000dz,Gnendiger:2017pys}.
Scalar products outside the Levi-Civita tensors keep their $d$-dimensional values.
Since bosonic diagrams have no closed fermion loops, the only traces are those of the quark and muon lines, and in Sec.~\ref{sec:readpoint} we show that their reading points do not affect the amplitude.
The scalar integrals of the amplitude belong to 330 families.

\subsection{Reduction to master integrals}
\label{sec:reduction}

We reduce the integrals by IBP identities~\cite{Chetyrkin:1981qh,Tkachov:1981wb} with the Laporta algorithm~\cite{Laporta:2000dsw} with \kira{} in four steps.
\begin{enumerate}
\item We find the symmetries between sectors of all 330 families in one combined run.
\item For each family we choose a $d$-factorizing basis of masters~\cite{Smirnov:2020quc,Usovitsch:2020jrk}, whose IBP coefficients have denominators that factorize into a function of $d$ and a function of the kinematics.
The union of these bases, ordered consistently with the symmetries, is the preferred master list of every family.
\item Each family is reduced with this preferred list, using finite-field methods~\cite{vonManteuffel:2014ixa,Peraro:2016wsq,Peraro:2019svx}.
\item We collect the masters of all families into one list of 4\,774 distinct masters.
\end{enumerate}
The basis search requires all scales to be kept symbolic: at a numerical slice, where $t$ and all masses are fixed multiples of $s$, a mixed factor such as $ds-4m_\mu^2$ cannot be distinguished from a function of $d$ alone.
With symbolic kinematics the reductions of all 330 families give the same masters and identical reduction tables.
Every integral of the amplitude is either represented in the reduction tables or scaleless.

\subsection{Master integrals}
\label{sec:masters}

The masters are evaluated with \amflow{}, which implements the auxiliary-mass-flow method~\cite{Liu:2017jxz,Liu:2020kpc,Liu:2021wks,Liu:2022mfb} for solving the differential equations of the masters~\cite{Kotikov:1990kg,Remiddi:1997ny,Gehrmann:1999as,Argeri:2007up,Henn:2013pwa}. A related approach introduces the auxiliary parameter through the Feynman-parameter representation~\cite{Hidding:2022ycg}. Other numerical approaches include series expansions of the differential equations~\cite{Moriello:2019yhu,Hidding:2020ytt,Prisco:2025wqs} and sector decomposition~\cite{Borowka:2017idc,Smirnov:2021rhf}.

The coefficients of the masters in the bare amplitude reach $10^{21}$ in $e=1$ units, while their sum is ${\cal O}(10^{-3}$--$10^{3})$.
The precision of each master is chosen accordingly, and the bare sum is evaluated without any cut-off on small coefficients.

For non-Fuchsian top blocks at $\eta=\infty$, where $\eta$ is the auxiliary mass parameter, the differential-equation solver of the \amflow{} version we used sets free boundary coefficients to zero, which yields masters of size $10^{30}$--$10^{68}$.
We corrected the solver and used the corrected version for all evaluations after this fix.

The one-loop and self-energy masters agree with independent closed-form evaluations, i.e.\ $A_0$ and Feynman-parameter representations of $B_0$, to $4\times10^{-48}$ or better.
The two-loop vacuum masters with a closed $\Gamma$-function form~\cite{Davydychev:1992mt}, 76 of the 164 vacuum masters of the bosonic counterterms, agree with it to $7\times10^{-39}$, so that the precision tags of \amflow{} are conservative.

\section{Results}
\label{sec:results}

All numbers below are in units of $\alpha^4$ (Sec.~\ref{sec:setup}).
We use the benchmark point and inputs of Ref.~\cite{Armadillo:2026fer}:
$s=10\,000$~GeV$^2$, $t=-2\,500$~GeV$^2$, $\mu_R=M_Z$, $M_Z=91.1535$~GeV, $\Gamma_Z=2.49430$~GeV, $M_W=80.3580$~GeV, $\Gamma_W=2.08400$~GeV, $M_H=125.250$~GeV, $m_t=172.690$~GeV, $m_\tau=1.77686$~GeV, $m_\mu=0.105660$~GeV, $m_e=0.510998$~MeV.
All other fermions, including the $b$ quark, are massless.

Table~\ref{tab:ircanc} gives the three terms of Eq.~\eqref{eq:subtracted} for each power of $\epsilon$. The poles cancel with relative residues
\begin{equation}
\frac{|\text{sum}_k|}{\max\big(|R_{1,b}|,|R_{2,b}|,|R_{3,b}|\big)_k}=
\begin{cases}1.6\times10^{-9},&k=-4,\\ 2.8\times10^{-9},&k=-3,\\ 2.1\times10^{-8},&k=-2,\\ 1.7\times10^{-9},&k=-1.\end{cases}
\end{equation}
These residues are set by the ten significant digits to which the bare two-loop sum was recorded. With the bare sum at the full precision of the masters they drop to $2.9\times10^{-9}$, $4.5\times10^{-10}$, $2.3\times10^{-10}$ and $7.9\times10^{-11}$. The finite remainder is
\begin{equation}
\boxed{\langle\M^{(0,0)}|\M^{(0,2),\fin}_\bos\rangle=224\,944.88-27\,305.45\,i}.
\end{equation}
This value holds at the benchmark point in the 't~Hooft--Feynman gauge.
Its gauge independence is supported by the cancellation of all poles and the gauge independence of the counterterm combinations of Sec.~\ref{sec:checks}. The finite part has not yet been evaluated at a second gauge.

\begin{table}[t]
\centering
\small
\caption{Laurent coefficients of the three terms of Eq.~\eqref{eq:subtracted} and their sum at $s=10\,000$~GeV$^2$, $t=-2\,500$~GeV$^2$. $R_{1,b}=\langle\M^{(0,0)}|\M^{(0,2)}_\bos\rangle$ is UV renormalized. $\langle00|00\rangle$ and $\langle00|01^\fin_\bos\rangle$ are short for $\langle\M^{(0,0)}|\M^{(0,0)}\rangle$ and the pole-free $\langle\M^{(0,0)}|\M^{(0,1),\fin}_\bos\rangle$.}
\label{tab:ircanc}
\begin{tabular}{c|r|r|r|r}
\toprule
 & $R_{1,b}$ & $R_{2,b}=-\I^{(0,2)}_\bos\langle00|00\rangle$ & $R_{3,b}=-\I^{(0,1)}\langle00|01^\fin_\bos\rangle$ & sum\\
\midrule
$\epsilon^{-4}$ & $4.299048543$ & $-4.299048536$ & $0$ & $7\times10^{-9}$\\
$\epsilon^{-3}$ & $-250.642636$ & $250.642635$ & $3\times10^{-12}$ & $-7\times10^{-7}$\\
                & $+87.788085\,i$ & $-87.788085\,i$ & & $-3\times10^{-7}\,i$\\
$\epsilon^{-2}$ & $903.155864$ & $-2\,815.234536$ & $1\,912.078732$ & $6\times10^{-5}$\\
                & $-2\,321.241136\,i$ & $+2\,436.441829\,i$ & $-115.200644\,i$ & $+5\times10^{-5}\,i$\\
$\epsilon^{-1}$ & $52\,535.85569$ & $-9\,817.973047$ & $-42\,717.88261$ & $4\times10^{-5}$\\
                & $-30\,469.49262\,i$ & $+7\,496.236872\,i$ & $+22\,973.25565\,i$ & $-1\times10^{-4}\,i$\\
$\epsilon^{0}$  & $615\,462.37$ & $-13\,623.08$ & $-376\,894.41$ & $224\,944.88$\\
                & $-188\,900.78\,i$ & $+9\,617.33\,i$ & $+151\,978.01\,i$ & $-27\,305.45\,i$\\
\bottomrule
\end{tabular}
\end{table}

Table~\ref{tab:pieces} breaks $R_{1,b}$ down into the pieces of Eq.~\eqref{eq:pieces}.
At $\epsilon^0$ the bare two-loop diagrams and the one-loop counterterm diagrams ${\rm ct}_1$ are each more than six times larger than $R_{1,b}$.
$R_{2,b}$ at $\epsilon^{-4}$ equals $-\Gamma_0'^2/32$ times the Born interference.

\begin{table}[t]
\centering
\footnotesize
\setlength{\tabcolsep}{4pt}
\caption{Pieces of the UV-renormalized bosonic interference, Eq.~\eqref{eq:pieces}. The $\epsilon^{-4}$ coefficient, $4.29905$, comes from the bare diagrams only.}
\label{tab:pieces}
\begin{tabular}{l|r|r|r|r}
\toprule
 & $\epsilon^{-3}$ & $\epsilon^{-2}$ & $\epsilon^{-1}$ & $\epsilon^{0}$\\
\midrule
bare & $-1\,133.41+159.14\,i$ & $100\,306.2-26\,715.6\,i$ & $733\,755.1-165\,597.7\,i$ & $4\,086\,007.7-631\,998.1\,i$\\
${\rm ct}_1$ & $808.09-71.61\,i$ & $-166\,361.9+36\,294.2\,i$ & $-959\,899.7+186\,351.0\,i$ & $-3\,976\,553.5+544\,679.3\,i$\\
$w$ & $74.68+0.26\,i$ & $-9\,326.0+1\,367.5\,i$ & $-102\,687.9+13\,058.2\,i$ & $-913\,602.3+98\,406.5\,i$\\
$w_{\rm ct}$ & -- & $6\,982.2-616.1\,i$ & $62\,578.2-5\,697.9\,i$ & $477\,517.5-44\,702.8\,i$\\
${\rm ct}_2$ & -- & $67\,609.6-12\,667.7\,i$ & $310\,881.2-58\,702.1\,i$ & $883\,206.4-155\,666.7\,i$\\
${\rm wf}_2$ & -- & $1\,693.1+16.4\,i$ & $7\,909.0+119.0\,i$ & $58\,886.6+381.0\,i$\\
\midrule
$R_{1,b}$ & $-250.64+87.79\,i$ & $903.2-2\,321.2\,i$ & $52\,535.9-30\,469.5\,i$ & $615\,462.4-188\,900.8\,i$\\
\bottomrule
\end{tabular}
\end{table}

\section{One-loop squared and the double-virtual hard function}
\label{sec:oneloopsq}

The conjugate one-loop amplitude carries conjugated complex masses and the opposite $i0$ prescription.
Therefore, the square $\langle\M^{(0,1)}|\M^{(0,1)}\rangle$ is not built from products of the amplitude's own integrals.
Instead we decompose the renormalized one-loop amplitude onto a basis of coupling-free spinor structures~\cite{Peraro:2020sfm},
\begin{align}
V(h_0,h_1)&=[\bar v_2\gamma^\nu\omega_{h_0}u_1][\bar u_3\gamma_\nu\omega_{h_1}v_4],\label{eq:structures}\\
S(h_0,h_1)&=[\bar v_2\slashed p_3\omega_{h_0}u_1][\bar u_3\omega_{h_1}v_4],
\end{align}
eight structures ${\cal S}_i$ with chiralities $h_0,h_1=\pm$, which span the eight helicity amplitudes of a massless quark and a massive lepton pair.
The projections $P_i=\sum_{\rm spins}{\cal S}_i^*\M^{(0,1)}$ are computed in the same \form{} chain as the interference, with the same Kreimer trace for the loops.
The form factors follow from $f=G^{-1}P$, where $G_{ij}=\sum_{\rm spins}{\cal S}_i^*{\cal S}_j$ is the $d$-dimensional Gram matrix of the same trace path.
Then
\begin{equation}
\langle\M^{(0,1)}|\M^{(0,1)}\rangle=f^\dagger G f .
\end{equation}
The part of $\M^{(0,1)}$ outside the span of the ${\cal S}_i$ is evanescent.
Its overlap with the structures is ${\cal O}(\epsilon)$, and after IR subtraction its coefficients are finite, because the IR poles are proportional to the tree and the boxes are UV finite.
Therefore $\langle\M^{(0,1),\fin}|\M^{(0,1),\fin}\rangle$ is exact at $\epsilon^0$.
The pole and finite coefficients of the unsubtracted square depend on the evanescent part and are not physical by themselves.

The result is given in Tab.~\ref{tab:oneloopsq}, which lists the three parts at the benchmark point.

\begin{table}[t]
\centering
\caption{Square of the IR-subtracted one-loop amplitude at $s=10\,000$~GeV$^2$, $t=-2\,500$~GeV$^2$. The last column is the largest residual pole coefficient.}
\label{tab:oneloopsq}
\begin{tabular}{lrr}
\toprule
part & $\epsilon^0$ & largest pole\\
\midrule
$\langle F_b|F_b\rangle$ (bosonic) & $429\,332.20993847$ & $1.3\times10^{-10}$\\
$2\,{\rm Re}\langle F_b|F_f\rangle$ (fermionic class) & $-253\,778.83757331$ & $7.6\times10^{-11}$\\
$\langle F_f|F_f\rangle$ (fermionic class) & $126\,983.48931980$ & $5.2\times10^{-14}$\\
\midrule
$\langle\M^{(0,1),\fin}|\M^{(0,1),\fin}\rangle$ & $302\,536.86168496$ & $5.3\times10^{-11}$\\
\bottomrule
\end{tabular}
\end{table}

Combining Tab.~\ref{tab:oneloopsq} with the two-loop interference of Sec.~\ref{sec:results}, the bosonic part of Eq.~\eqref{eq:H2} is
\begin{equation}
H^{(2)}_\bos=2\,{\rm Re}\langle\M^{(0,0)}|\M^{(0,2),\fin}_\bos\rangle+\langle F_b|F_b\rangle=449\,889.76+429\,332.21=\boxed{879\,221.97}.
\end{equation}
Note that the one-loop square contributes almost half of this value.
The fermionic class of $H^{(2)}$ receives $2\,{\rm Re}\langle F_b|F_f\rangle+\langle F_f|F_f\rangle=-126\,795.35$ from the one-loop square.

We checked the one-loop square in three ways.
First, $F_b$ is pole free in every structure separately, to $8\times10^{-19}$ at $\epsilon^{-2}$ and $6.8\times10^{-12}$ at $\epsilon^{-1}$ on a finite part of about 600, and for $F_f$ the residual is $2.5\times10^{-16}$.
Second, the complete one-loop square, recomputed in the gauge $\xi_A=2$, $\xi_W=\xi_Z=1$ with 50-digit masters, agrees with the result in the 't~Hooft--Feynman gauge to $6\times10^{-15}$ (relative).
The gauge check covers only the photon gauge parameter: the one-loop interference was tested at seven gauges (Sec.~\ref{sec:checks}), but the structure projections needed for the square exist only at $\xi_W=\xi_Z=1$.
Third, before IR subtraction, the leading pole of the bosonic square is $8.5980970724\,\epsilon^{-4}$, which equals $(\Gamma'_0/4)^2\langle\M^{(0,0)}|\M^{(0,0)}\rangle$ exactly, with $H^{(0)}=\langle\M^{(0,0)}|\M^{(0,0)}\rangle=10.881966607237-11.677240653183\,\epsilon$ in units of $(4\pi\alpha)^2$ ($3.627322$ with the spin and color average).

\section{Fermionic class and the complete hard function}
\label{sec:fermionic}

We have recomputed the fermionic class with the same chain, in order to combine it with the bosonic class into the complete $H^{(2)}$ and to compare with Ref.~\cite{Armadillo:2026fer}.
For this comparison we use the muon-mass convention of Ref.~\cite{Armadillo:2026fer}: $m_\mu$ is kept only in the diagrams with a photon coupling to the open muon line (class A), and set to zero elsewhere (class B).
With this convention the poles cancel only up to ${\cal O}(m_\mu^2)$ terms.
All counterterms, self-energies, one-loop inputs and IR terms are recomputed in the same set-up.

Class A consists of 433 and class B of 4\,061 bare two-loop diagrams.
The bare class sums agree with an independent generation of the diagrams with different master bases to $10^{-10}$ (class A) and $10^{-16}$ (class B).

The result is given in Tab.~\ref{tab:fer}, which lists the three terms of Eq.~\eqref{eq:subtracted} for the fermionic class.
The pole residues are about $10^{-6}$ of the individual terms, the ${\cal O}(m_\mu^2)$ level of the class A/B convention.
A run with the full muon mass in all diagrams differs from the result by $2.6\times10^{-6}$ (relative, in modulus), the expected ${\cal O}(m_\mu^2)$ effect.

\begin{table}[t]
\centering
\small
\caption{Fermionic class: the three terms of Eq.~\eqref{eq:subtracted} at the benchmark point, with the muon mass kept only in class A, as in Ref.~\cite{Armadillo:2026fer}.}
\label{tab:fer}
\begin{tabular}{c|r|r|r|r}
\toprule
 & $R_{1,f}$ & $R_{2,f}$ & $R_{3,f}$ & sum\\
\midrule
$\epsilon^{-3}$ & $-35.46731172$ & $35.46715042$ & $0$ & $-1.6\times10^{-4}$\\
$\epsilon^{-2}$ & $1\,856.026349$ & $-1\,207.812152$ & $-648.210535$ & $0.0037$\\
                & $+374.964422\,i$ & $+241.417235\,i$ & $-616.378493\,i$ & $+0.0032\,i$\\
$\epsilon^{-1}$ & $-35\,083.58613$ & $9\,463.557030$ & $25\,620.06955$ & $0.040$\\
                & $-4\,774.07445\,i$ & $-5\,495.615840\,i$ & $+10\,269.72406\,i$ & $+0.034\,i$\\
$\epsilon^{0}$  & $-529\,124.0356$ & $32\,550.22252$ & $36\,267.71887$ & $-460\,306.0942$\\
                & $+90\,927.9969\,i$ & $-16\,686.35812\,i$ & $+52\,963.02028\,i$ & $+127\,204.6591\,i$\\
\bottomrule
\end{tabular}
\end{table}

\subsection{\texorpdfstring{Comparison with Ref.~\cite{Armadillo:2026fer}}{Comparison with the published fermionic result}}
$R_{2,f}$ and $R_{3,f}$ agree with Ref.~\cite{Armadillo:2026fer} at every printed digit, and the poles of $R_{1,f}$ agree up to the ${\cal O}(m_\mu^2)$ terms.
At $\epsilon^0$, Ref.~\cite{Armadillo:2026fer} defines the renormalized $Z$ mass in the presence of $\gamma Z$ mixing through $\hat\Gamma_{ZZ}(\mu_Z^2)=0$ with the $\delta Z_{AZ}$ of the background-field Ward identity.
Converted to this definition, our value moves by $+5\,340.3-8\,771.3\,i$, and the remaining difference is $+310.99-146.46\,i$, $0.07\%$ of the total. We traced this difference to the $\gamma_5$ reading point in closed fermion loops.

\subsection{Reading point in closed fermion loops}
With the marker $\gamma^\rho\gamma_\rho$ of Sec.~\ref{sec:readpoint} placed after the first propagator of every closed loop, the one-loop amplitudes (whose closed loops are bubbles) and class A do not change.
In class B the finite part moves by $+311.236-145.749\,i$, while the poles stay unchanged to $2\times10^{-4}$.
With this moved reading point our total agrees with Ref.~\cite{Armadillo:2026fer} to $-0.24-0.71\,i$, i.e.\ to $1.6\times10^{-6}$ of the total, against a shift of $7\times10^{-4}$.

The shift comes from the closed fermion triangles of the third generation, $+311.235-145.747\,i$, up to $2\times10^{-3}$.
In the contributing triangles the open quark or muon line emits a pair of bosons, which meet in the triangle, and the triangle emits the $s$-channel $Z$ or photon to the other open line.
Within the first and second generations the lepton and quark triangles cancel at $\epsilon^{-1}$ and $\epsilon^0$, as in the anomaly cancellation~\cite{Adler:1969gk,Bell:1969ts,Bouchiat:1972iq,Gross:1972pv}.
In the third generation, however, only the pole terms cancel, while the finite terms do not, because $m_t\ne m_b$.
Within the third generation the $W^+W^-$ pairs cancel between the $(t,b)$ and $(\tau,\nu_\tau)$ triangles, and the $ZZ$ pairs cancel to $10^{-8}$.
The whole shift comes from the triangles with an internal photon: $+123.22+107.85\,i$ from $\gamma\gamma$ pairs and $+188.02-253.59\,i$ from $\gamma Z$ pairs.
The splitting $m_t\ne m_b$ also matters in the three-loop mixed EW--QCD corrections to $\Delta r$, where the Adler--Bardeen theorem~\cite{Adler:1969er} does not apply to triangles with both top and bottom quarks, which gives a nonzero, UV-finite contribution~\cite{Dubovyk:2026nhx}.

\subsection{The consistent reading point}
In the Kreimer scheme $\gamma_5$ has to be read at axial vertices and not next to a pure vector vertex~\cite[Sec.~2]{Kreimer:1993bh}.
In particular, a reading point next to a photon breaks the photon Ward identity of the triangle at ${\cal O}(\epsilon)$.
We checked this at one loop for the third-generation triangle $V_3(p_1+p_2)\to\gamma(p_1)Z(p_2)$ with $p_1^2=p_2^2=0$, the configuration of the collinear photon, computed in the same chain.
Reading at the $s$-channel vertex $V_3$ or next to the internal $Z$, the identity $p_1\cdot\Gamma=0$ holds to all orders in $\epsilon$ after the generation sum.
Reading next to the photon, however, it fails at ${\cal O}(\epsilon)$ by $1.64964+1.27326\,i$ ($V_3=Z$) and $5.44187+4.17082\,i$ ($V_3=\gamma$).

At two loops we placed the reading point vertex by vertex in the 222 third-generation triangles of class B. All readings that keep the photon Ward identity give one result: the two positions at $V_3$ agree exactly, and the readings next to the internal $Z$, which is Kreimer's rule where $V_3$ is a photon, agree with them to $4\times10^{-15}$.
Every reading next to an internal photon gives the same nonzero shift: $+376.031-507.188\,i$ in the $\gamma Z$ triangles and $+123.220+107.847\,i$ in the $\gamma\gamma$ triangles.
Note that the pole terms differ by at most $1.4\times10^{-13}$.
Triangles with three photons vanish for every reading (Furry's theorem~\cite{Furry:1937zz}).

Our default reading point, at the $s$-channel vertex, keeps the photon Ward identity in every triangle and gives the consistent result.
The moved reading point of the comparison above, which reproduces the value of Ref.~\cite{Armadillo:2026fer}, is next to the internal photon in half of the $\gamma Z$ triangles and in all $\gamma\gamma$ triangles.
Ref.~\cite{Armadillo:2026fer} does not state its reading point in the closed loops, so the identification with its result rests on this numerical agreement.
This reproduces the full difference, $\tfrac12(376.031-507.188\,i)+(123.220+107.847\,i)=311.235-145.747\,i$.
Four further tests establish the mechanism.
First, we show that the shift is infrared.
We gave the internal photons of the boson pair the complex mass $\mu_Z$, keeping their couplings.
In this case every reading gives the same result: the differences between photon-adjacent and default readings drop from $10^2$ to $10^{-24}$, while the per-species shifts, of order $10^2$, still cancel in the generation sum as for the $ZZ$ and $W^+W^-$ pairs.

Second, the shift is reproduced quantitatively, without any fitted parameter, by the collinear region of the massless internal photon.
In that region the photon couples to the triangle only through $p_1\cdot\Gamma$.
With a photon-adjacent reading, the one-loop triangle of a fermion $f$ with mass $m_f$, photon momentum $k=xp_1$ ($k^2=0$) and second boson momentum $r=q-k$ ($q=p_1+p_2$, $r^2=(1-x)s$), contracted as $p_{1\mu}\Gamma^{\mu\nu\rho}(k,r)={\cal W}(x)\,\epsilon^{\nu\rho p_1p_2}$, gives
\begin{equation}
{\cal W}(x)\propto \frac{N_c\,Q_f\,(v_3a_Z+a_3v_Z)}{x}\,\frac{d-4}{d-2}\,\Big[B(s)-r^2B(r^2)+2m_f^2\,x\,C(0,r^2,s)\Big],
\end{equation}
where $Q_f$ is the charge of $f$, $v_3,a_3$ and $v_Z,a_Z$ its vector and axial couplings to the $s$-channel boson and to the $Z$, $B(p^2)$ the one-loop bubble with two propagators of mass $m_f$, and $C(0,r^2,s)$ the triangle with these external virtualities and internal mass $m_f$.
Its $\epsilon^0$ term is the species-independent anomaly, which cancels per generation, while its ${\cal O}(\epsilon)$ term is mass dependent.
The default and $Z$-adjacent readings, on the other hand, give $p_1\cdot\Gamma=0$ to all orders, also off shell.
In the outer loop, analyzed by the method of regions~\cite{Beneke:1997zp}, the ultraviolet region is excluded by the massive-photon test, the soft-photon region vanishes and the soft-quark region is power suppressed.
The collinear regions give a single $1/\epsilon$ with the kernel $(1-x)$ times the propagator of the second boson.
The product of collinear pole, ${\cal O}(\epsilon)$ violation and kernel, summed over both collinear directions, is compared with the two-loop result in Tab.~\ref{tab:collinear}.
It agrees to $10^{-10}$, the precision to which the two-loop shifts were recorded, species by species and for the sum.

\begin{table}[t]
\centering
\footnotesize
\setlength{\tabcolsep}{3pt}
\caption{Reading-point shift of the third-generation photon triangles in class B: collinear reconstruction from the one-loop photon Ward-identity violation versus the full two-loop calculation.}
\label{tab:collinear}
\begin{tabular}{lrrr}
\toprule
photon-adj. $-$ default, $\epsilon^0$ & collinear prediction & two-loop result & rel.\ diff.\\
\midrule
$\gamma\gamma$ pairs ($s$-channel $Z$) & $123.2197045+107.8467702\,i$ & $123.2197045+107.8467702\,i$ & $6.5\times10^{-11}$\\
$\gamma Z$ pairs, $s$-channel $\gamma$ & $127.0507287-148.2767695\,i$ & $127.0507287-148.2767695\,i$ & $1.3\times10^{-10}$\\
$\gamma Z$ pairs, $s$-channel $Z$ & $248.9800866-358.9108287\,i$ & $248.9800865-358.9108286\,i$ & $1.3\times10^{-10}$\\
\midrule
moved reading (value of Ref.~\cite{Armadillo:2026fer}) & $311.2351122-145.7470289\,i$ & $311.2351121-145.7470289\,i$ & $8.1\times10^{-11}$\\
\bottomrule
\end{tabular}
\end{table}

Third, we show that the gauge parameter of the internal photon does not see the effect.
We computed the $\xi_A=2$ minus $\xi_A=1$ part of the internal photon propagators in all 36 third-generation photon triangles, for the default, photon-adjacent and $Z$-adjacent readings.
It vanishes exactly for every reading, because the longitudinal photon also contracts the open massless quark line and collapses each emission ordering to a contact term without a parity-odd structure.
A test of gauge-parameter independence or of the background-field Ward identities therefore cannot detect the reading-point term. Only a change of the reading point, as here, exposes it.

The photon-adjacent term is thus a nonuniversal collinear term, which the universal IR operators of Refs.~\cite{Armadillo:2025mfx,Armadillo:2026fer} do not remove.
Only a reading that keeps the photon Ward identity is consistent with these operators and with a real-virtual contribution computed with Ward-identity-respecting amplitudes.
A photon-adjacent prescription could be consistent only if the real-virtual contribution were computed with the same reading point, as required in Ref.~\cite{Chen:2024g5anchor}.
The anchoring prescription of Refs.~\cite{Chen:2023anom,Chen:2024g5anchor}, which averages over the vertices where external momenta enter the loop, gives yet another value if all three triangle vertices are included, $+207.49-97.16\,i$ relative to our default. Restricted to the axial vertices it reproduces our default exactly.

Finally, we repeated the calculation of the third-generation photon triangles in the 't~Hooft--Veltman--Breitenlohner--Maison (BMHV) scheme~\cite{tHooft:1972tcz,Breitenlohner:1977hr}, in which the closed trace is cyclic and there is no reading point.
Note that at one loop the BMHV triangle keeps both photon Ward identities to all orders in $\epsilon$.
At two loops, summed over the generation, the BMHV result equals our default reading to $3\times10^{-13}$ in all three subsets ($\gamma Z$, $\gamma\gamma$, $\gamma Z$ with an $s$-channel photon), with a massless and with a massive internal photon. Per species BMHV differs from the default by terms of order $10^2$ with single poles, which cancel exactly in the generation sum, as for the readings next to the internal $Z$.
No finite symmetry-restoring counterterm~\cite{Martin:1999cc,Belusca-Maito:2020ala} is therefore needed for these diagrams at this order.
Relative to the moved reading, which reproduces Ref.~\cite{Armadillo:2026fer}, the BMHV result differs by the full shift of Tab.~\ref{tab:collinear}.
With the consistent reading the remaining dependence on the reading point is below $10^{-14}$.
The bosonic class, finally, has no closed fermion loops and is therefore not affected.

\subsection{Complete hard function}
With the consistent reading point, $2\,{\rm Re}\langle\M^{(0,0)}|\M^{(0,2),\fin}_\fer\rangle=-920\,612.19$.
Together with the fermionic parts of the one-loop square (Tab.~\ref{tab:oneloopsq}) and the bosonic class of Sec.~\ref{sec:oneloopsq}, at $\mu_R=\mu_{\rm IR}=M_Z$, expanded in the $\msbar$ coupling of Sec.~\ref{sec:uv}:
\begin{align}
H^{(2)}_\fer&=-920\,612.19-126\,795.35=-1\,047\,407.54,\nonumber\\
H^{(2)}&=H^{(2)}_\bos+H^{(2)}_\fer=879\,221.97-1\,047\,407.54=\boxed{-168\,185.57}.
\label{eq:H2full}
\end{align}
The two classes are of similar size and opposite sign, and cancel to $19\%$ of the bosonic class.
With $\alpha\approx1/128$, $(\alpha/4\pi)^2H^{(2)}$ amounts to $+3.1\%$ (bosonic) and $-3.7\%$ (fermionic) of $H^{(0)}$, in total to $-0.6\%$, so that neither class alone approximates the second-order correction.
The numerical uncertainty of these results, propagated linearly from the precision estimates of the masters through the bare sums, is below $5\times10^{-3}$, i.e.\ $3\times10^{-8}$ of $H^{(2)}$ and two orders of magnitude below the last printed digit. It is dominated by the bosonic bare sum, whose largest terms exceed the result by 19 orders of magnitude at $\epsilon^0$. The pole cancellation and the comparison of masters with closed forms (Sec.~\ref{sec:masters}) show that these estimates are conservative.
Our $H^{(2)}_\fer$ uses the muon-mass convention of Ref.~\cite{Armadillo:2026fer}, i.e.\ $m_\mu=0$ in class B.
Keeping $m_\mu$ also in class B changes $H^{(2)}$ by $-1.38$, i.e.\ by $8\times10^{-6}$ of its value.
With the photon-adjacent reading, which reproduces the value of Ref.~\cite{Armadillo:2026fer}, $H^{(2)}_\fer$ would instead be larger by $2\,{\rm Re}(311.235-145.747\,i)=622.47$.
For reference, the lower orders at the benchmark point are $H^{(0)}=10.881967$ and $H^{(1)}=4\,302.177-1\,458.474=2\,843.703$, where the two terms are the bosonic and fermionic classes, in the units of Eq.~\eqref{eq:Hexp}.

\section{Validation}
\label{sec:checks}

We validate the calculation in layers, i.e.\ each layer is tested before the next one is built on it, and each test has an acceptance criterion fixed before it is run.
Table~\ref{tab:tests} summarizes the tests. The rest of this section describes them.
\begin{table}[t]
\centering
\footnotesize
\caption{Internal tests of the calculation. The numbers are the largest relative or absolute deviation, as described in the text.}
\label{tab:tests}
\begin{tabular}{p{3.1cm}p{7.2cm}p{3.2cm}}
\toprule
stage & test & result\\
\midrule
Feynman rules & 11 scalar--ghost vertices vs.\ {\tt SM.mod}, counterterm vertices from two independent implementations & identical\\
tree & Born and counterterm trees at 8 gauges, symbolic in $\epsilon$ and kinematics & exactly $\xi$-independent\\
one loop & complete renormalized, IR-subtracted interference at 7 gauges, $\epsilon^{-2}$--$\epsilon^2$ & $\le1.4\times10^{-26}$\\
& bosonic $\M^{(0,1),\fin}_\bos$ pole free & $6\times10^{-40}$, $5\times10^{-17}$\\
& IR operator: angular term at 2 points, 70 digits & $<10^{-60}$\\
tadpole & $\Sigma^{G_0}_b(0)$ vs.\ $\delta t_b$, 3 gauges, $\epsilon^{-1}$--$\epsilon^1$ & 39 digits\\
$W$, $Z$ masses & $r_2$ at 3 gauges, $\epsilon^{-2}$--$\epsilon^0$ & $10^{-19}$\\
& RG prediction of $r_2[\epsilon^{-2}]$ & $1.5\times10^{-15}$\\
external WF & one-loop constants reproduced, no $\epsilon^{-3}$, $\epsilon^{-4}$, products of first-order constants bilinear & exact\\
reduction & every integral represented or scaleless & complete\\
masters & closed forms for one-loop, self-energy and vacuum masters & $\le7\times10^{-39}$\\
amplitude & poles $\epsilon^{-4}$--$\epsilon^{-1}$ of Eq.~\eqref{eq:subtracted} & $2.1\times10^{-8}$\\
one-loop square & poles, $\xi_A=2$ vs.\ $\xi_A=1$ & $6.8\times10^{-12}$, $6\times10^{-15}$\\
$\gamma_5$ & open-line reading point moved: one loop, bare fermionic two loop & identical\\
& closed loops: readings that keep the photon Ward identity & $4\times10^{-15}$\\
& massive internal photon, collinear reconstruction of the shift, $\xi_A$ of the internal photon & $10^{-24}$, $10^{-10}$, exact\\
& BMHV scheme vs.\ default reading, generation-3 photon triangles & $3\times10^{-13}$\\
fermionic class & poles (class A/B $m_\mu$ convention), bare sums vs.\ independent generation & $10^{-6}$, $10^{-10}$\\
external benchmark & $pp\to t\bar tW$ at BP2 of Ref.~\cite{Becchetti:2026yxl}, same chain without the agent & $\ge13$ digits\\
\bottomrule
\end{tabular}
\end{table}

\subsection{Feynman rules and trees}
The scalar--ghost vertices of the linear $R_\xi$ gauge agree with {\tt SM.mod}.
The vertices including the counterterms through second order are generated in two ways.
The first is a {\sc Mathematica}~\cite{Mathematica} converter, which reads {\tt SM.mod} of \feynarts, keeps the gauge parameters symbolic and differentiates the full bare action.
The second is a separate {\sc Python} program, which starts from the model in the 't~Hooft--Feynman gauge and adds the $\xi$-dependent terms, i.e.\ the propagators, the Goldstone and ghost masses and the gauge-fixing mass shift in the counterterms.
The two models agree symbolically on every vertex, 372 in the model with and 348 in the model without light-fermion Yukawa couplings, of which 43 depend on $\xi$ in each model.
The Born amplitude and the one-loop counterterm trees, computed symbolically in $\epsilon$ and in the kinematics, are identical at eight gauge points, among them $(\xi_A,\xi_W,\xi_Z)=(1,1,1)$, $(1,2,2)$, $(1,\tfrac32,\tfrac52)$, $(2,1,1)$ and $(1,2,1)$.

\subsection{One loop}
The complete one-loop interference, bosonic and fermionic, with the muon mass kept, renormalized and IR subtracted, is computed at seven gauges: $(1,1,1)$, $(2,\tfrac32,\tfrac52)$, $(2,1,1)$, $(1,2,1)$, $(1,1,2)$, $(1,2,2)$ and $(1,\tfrac32,\tfrac52)$.
Every coefficient from $\epsilon^{-2}$ to $\epsilon^2$ agrees with the $(1,1,1)$ result to at most $1.4\times10^{-26}$ in the units of $H^{(1)}$, $(4\pi\alpha)^2\alpha/(4\pi)$, and the subtracted poles are below $6\times10^{-28}$.
For the bosonic class alone, $|\M^{(0,1),\fin}_\bos\rangle$ is pole free to $6\times10^{-40}$ at $\epsilon^{-2}$ and to $5\times10^{-17}$ at $\epsilon^{-1}$, against individual poles of $9.7$ and $287$.

\subsection{Counterterms}
\label{sec:ctchecks}
For the tadpole, we compute the Goldstone self-energy at zero momentum, $\Sigma^{G_0}(0)$, which is proportional to the tadpole, with the same diagrammatic chain and closed-form vacuum integrals.
For the fermion loops, $\Sigma^{G_0}_f(0)/\delta t_f^{(1)}=-1/(2s_Wc_W)$ at $\epsilon^{-1}$, $\epsilon^0$ and $\epsilon^1$.
With this constant, the bosonic $\Sigma^{G_0}_b(0)$ reproduces Eq.~\eqref{eq:tadpole} to 39 digits at the same orders and at the three gauge points $(1,1,1)$, $(1,2,2)$ and $(2,1,1)$.
This checks both the formula and its $\xi$-dependence.

For the $W$ and $Z$ masses, the individual counterterms depend on the gauge, e.g.\ $\delta\mu_{Z,b}^{2\,(2)}[\epsilon^{-2}]$ is $0.01263$ at $(1,1,1)$ and $0.00878$ at $(1,2,2)$.
The two-loop part of $\delta c_W^2/c_W^2$,
\begin{equation}
r_2=\frac{\delta\mu_W^{2\,(2)}}{c_W^2}-\delta\mu_Z^{2\,(2)}-\delta\mu_Z^{2\,(1)}\Big(\frac{\delta\mu_W^{2\,(1)}}{c_W^2}-\delta\mu_Z^{2\,(1)}\Big),
\end{equation}
is gauge independent, because the tadpoles cancel in the ratio.
We computed the bosonic $r_2$ at $(\xi_A,\xi_W,\xi_Z)=(1,1,1)$, $(1,2,2)$ and $(2,1,1)$.
The agreement is shown in Tab.~\ref{tab:r2}.
The fermionic $r_2$, including the products of fermionic and bosonic one-loop counterterms, agrees between $(1,1,1)$ and $(1,2,2)$ to $10^{-19}$.

\begin{table}[t]
\centering
\caption{Gauge independence of the two-loop bosonic part of $\delta c_W^2/c_W^2$ ($e=1$ units, $S_\epsilon$ kept).}
\label{tab:r2}
\begin{tabular}{crr}
\toprule
order & $r_{2,b}$ at $(1,1,1)$ & max.\ dev., $(1,2,2)$, $(2,1,1)$\\
\midrule
$\epsilon^{-2}$ & $0.0020251752998231549-8.601518845\times10^{-8}\,i$ & $10^{-20}$\\
$\epsilon^{-1}$ & $0.0057569692938050457+2.804554716\times10^{-5}\,i$ & $2\times10^{-20}$\\
$\epsilon^{0}$ & $0.0112357497602661866-6.577417226\times10^{-5}\,i$ & $10^{-19}$\\
\bottomrule
\end{tabular}
\end{table}

Furthermore, the $\epsilon^{-2}$ coefficient of $r_2$ is fixed by one-loop quantities.
With the $\msbar$ renormalization constants $Z_i$ of the couplings $a_i$, $\ln Z_i=\bar b_ia_i/\epsilon+(\bar b_ia_i)^2/(2\epsilon^2)+\dots$,
\begin{align}
r_2[\epsilon^{-2}]&=D_2+\tfrac12D_1^2,\qquad D_1=\bar b_2a_2-(w_1\bar b_1a_1+w_2\bar b_2a_2),\nonumber\\
D_2&=\tfrac12(\bar b_2a_2)^2-w_1(\bar b_1a_1)^2-w_2(\bar b_2a_2)^2+\tfrac12(w_1\bar b_1a_1+w_2\bar b_2a_2)^2,
\end{align}
with $a_1=g'^2/(16\pi^2)$, $a_2=g^2/(16\pi^2)$, $w_1=s_W^2$, $w_2=c_W^2$, and the one-loop $\beta$ coefficients $\bar b_1=\tfrac{20}3$ (fermionic) $+\tfrac16$ (bosonic), $\bar b_2=4$ (fermionic) $-\tfrac{43}6$ (bosonic).
The one-loop combination $(\delta\mu_W^{2\,(1)}/c_W^2-\delta\mu_Z^{2\,(1)})[\epsilon^{-1}]=D_1$ holds to $10^{-16}$ for both classes.
The two-loop prediction is met to $1.1\times10^{-15}$ (fermionic) and $1.5\times10^{-15}$ (bosonic).

For the external WF, the one-loop constants are reproduced from the muon self-energy tables, there are no $\epsilon^{-3}$ or $\epsilon^{-4}$ terms, and the coefficients of the tree with WF insertions on both lines are purely bilinear.

\subsection{Pole cancellation and soft-photon factorization}
The most stringent test is the pole cancellation of Tab.~\ref{tab:ircanc}.
The IR operator, the UV counterterms and the bare diagrams are computed independently, and none of them has free parameters.
The $\epsilon^{-4}$ and $\epsilon^{-3}$ poles test the bare amplitude and the soft-collinear structure of the IR operator, while the $\epsilon^{-2}$ and $\epsilon^{-1}$ poles in addition test the two-loop counterterms, the one-loop counterterm insertions, the external WF and the $W$-decoupling term.
A finer test is soft-photon factorization diagram by diagram.
The factorization of soft photons from individual diagrams goes back to Refs.~\cite{Yennie:1961ad,Grammer:1973db}, and the abelian IR structure at two loops has been used and tested in QED with massive leptons~\cite{Penin:2005kf,Becher:2007cu,Engel:2019nfw} and in the mixed QCD--QED corrections to Drell--Yan production~\cite{Kilgore:2011pa,deFlorian:2018wcj}.
A diagram with a loop photon between the two incoming quarks has an $\epsilon^{-3}$ coefficient equal to $\Gamma_0'/4$ times the $\epsilon^{-1}$ coefficient of its one-loop hard part, while a photon between a quark and the massive muon gives no $\epsilon^{-3}$ pole.
We evaluated the 1\,269 diagrams with a loop photon at an external-quark vertex separately, and grouped by their hard part they satisfy the factorization within the numerical precision.

\subsection{The \texorpdfstring{$\gamma_5$}{gamma5} reading point}
\label{sec:readpoint}
In the Kreimer scheme the trace of an odd string depends on where it is read.
Since bosonic diagrams have no closed fermion loops, the only reading points are those of the open quark and muon lines.
We move the reading point from $v(p_2)$ to $u(p_1)$ on the quark line and from $\bar u(p_3)$ to $v(p_4)$ on the muon line by inserting a marker $\gamma^\rho\gamma_\rho$ between the amplitude chain and the Born projector, where an odd string $A\,\gamma^\rho\gamma_\rho\,B$ is traced as $(-1)^{|B|}{\rm Tr}[B\,A\,\gamma_5]$.
This changes nothing, exactly: the complete bosonic and fermionic one-loop amplitudes are identical through $\epsilon^3$, and the bare fermionic two-loop amplitudes, in which the open lines carry two-loop subdiagrams, have identical master coefficients.
The reason is that the marker never separates two contracted indices of the same line, which is where the cut and the rotated trace differ.
The argument does not depend on the diagram, so that it holds for the bosonic two-loop diagrams as well.
The closed loops of the fermionic class are discussed in Sec.~\ref{sec:fermionic}.

\subsection{External benchmark of the computational chain}
\label{sec:ttw}
The tests above are internal.
As an external test, we used the same chain, without the agent, to compute a published two-loop amplitude of a different and kinematically more complex process, the leading-color two-loop QCD amplitude of the $2\to3$ process $pp\to t\bar tW$~\cite{Becchetti:2026yxl}.
At the benchmark point BP2 of Ref.~\cite{Becchetti:2026yxl} we reproduce the tree-level, one-loop and two-loop coefficients of the hard function, including the three color components of the two-loop coefficient, to all printed digits, i.e.\ to at least 13 significant digits, and the complete two-loop coefficient for $N_c=3$ and $n_l=5$ light flavors to 16 digits.

\section{Steering an LLM agent through the calculation}
\label{sec:llm}

Most of the implementation, running and record keeping of this calculation was done by an LLM coding agent (Claude Opus~5.5, by Anthropic, used through the Claude Code command-line interface) working in our repositories and on our computers.
On the development branch, 30 of the 43 commits between 12 and 19 November 2026 are co-authored by the agent. The other 13 were made before the code moved to the Linux server.
The server records up to 22 November 2026 cover: 9 main sessions (some of them continuations of earlier ones), 35 sessions of subagents started by the agent, 515 prompts from us and 9\,823 tool calls, about 193 hours of active session time (counting gaps between records of at most 30 minutes, and 134 to 245 hours for cuts between 15 and 60 minutes).
Work on the laptop, including the writing of this paper, is not included in these numbers.
The physics choices, the external tools and the decisive fixes at the tool boundaries were ours.
The same chain, run without the agent, reproduces a published two-loop amplitude of another process (Sec.~\ref{sec:ttw}).
We describe here how we steered the agent, because we think it is as important for judging the result as the tool versions are.
Everything in this section is taken from the project record (status reports, handoff documents, validation logs and commit history).

\subsection{Division of labor}

\begin{table}[t]
\centering
\footnotesize
\caption{Division of labor between us and the agent, from the project record.}
\label{tab:labour}
\begin{tabular}{p{6.8cm}p{6.8cm}}
\toprule
we & agent\\
\midrule
process, benchmark point, renormalization scheme, gauge and $\gamma_5$ scheme & extension of the model converter, \diagen{} and \form{} procedures to general linear $R_\xi$\\
scope of each stage and the order of the stages & driver scripts: chunking, resumption, completion records, merges\\
requirement that no diagram be dropped by a rule & exact \form{} speed-ups, each validated against the plain path\\
reduction strategy: global symmetries, $d$-factorizing preferred masters & running the reduction, the reduction audit\\
master-basis search with all scales free & coding of the counterterm recipes and of the IR rows\\
symbolic rebuild of the master basis, to check the reduction tables & checks: tadpole, RG tests of the charge and of $r_2$ (Sec.~\ref{sec:ctchecks}), gauge comparisons\\
fix of the \amflow{} solver at $\eta=\infty$ & per-diagram class tests\\
when to stop, pause or accept a sample (e.g.\ the rerun queue, the zero-diagram list) & status reports, handoff documents, this record\\
\bottomrule
\end{tabular}
\end{table}

Table~\ref{tab:labour} summarizes who did what.

\subsection{Staged authorization}
The work was split into gates, each to be passed before the next is built on it: algebra and model, exact trees, the complete renormalized one loop through ${\cal O}(\epsilon^2)$, the fermionic two loops, and finally the bosonic two loops.
Each stage was a \emph{decision} that we authorized explicitly, with a stated scope:
\begin{enumerate}
\item further one-loop gauge points, with the four points we named, $(1,2,1)$, $(1,1,2)$, $(1,2,2)$ and $(1,\tfrac32,\tfrac52)$,
\item an audit of the trace prescription and of the cached fermionic baseline,
\item a formal Ward and Slavnov--Taylor~\cite{Taylor:1971ff,Slavnov:1972fg} identity audit, which we deferred because we judged numerical checks sufficient at this stage,
\item the fermionic two loops with the full muon mass, and
\item the bosonic two loops, the subject of this paper.
\end{enumerate}
After each stage the agent stopped and reported, and the next stage started only on our word.
The handoff document of decision 4, for example, states that the agent must not start decision 5 and must keep $s=10\,000$~GeV$^2$, $t=-2\,500$~GeV$^2$.

\subsection{Rules of evidence}
Three rules governed what counted as a result:
\begin{itemize}
\item \emph{Acceptance criteria are fixed before the calculation.} For the one-loop gauge comparison, for example, every complex Laurent coefficient from $\epsilon^{-2}$ to $\epsilon^2$ had to agree to $10^{-20}$, written down before the runs.
Tolerances are never enlarged to make a test pass.
\item \emph{Failures are kept.} The validation log is a historical record.
Failed gates, their diagnosis and their fix stay in it, together with the failed outputs.
\item \emph{Infrastructure tests are not physics tests.} Status reports separate checks of the algebra or of the interfaces from physical cancellations, and state explicitly what has not been validated.
The status report written during the fermionic two-loop stage, for example, reads ``No full two-loop result is validated.''
\end{itemize}
Each numerical claim points to a file: JSON reports with hashes of the inputs, the commands and their exit codes.

\subsection{Protecting the baseline and the machines}
The agent worked on copies of the original chain and of the diagram generator, on a separate branch.
A SHA-256 snapshot of the 540 files of the original chain and of the diagram generator was checked after each stage, and no reset, clean or deletion of original results was allowed.
Installed tools were not modified.
The agent was not allowed to look into the \kira{} program at all, not even to list the files of its installation with \texttt{ls}.
It used \kira{} only through its job files and its output.
Each gauge point ran in a fresh sandbox with its own immutable manifest.
In the prototype stages, every process ran with a fixed time limit (30, 120 or 600 seconds) and unrestricted two-loop jobs were forbidden.
The agent was not to start subagents unless asked, and the number of concurrent \amflow{} jobs was capped.
The driver scripts of the production runs are stored unchanged.

\subsection{Continuity across sessions}
The calculation spanned many agent sessions and two machines, a laptop and a Linux server.
Continuity rested on written handoffs.
They record the authorized scope and its limits, the locations of tools and data, the accepted evidence that must not be recomputed, and the next steps.
A new session started from the handoff and the status report, not from memory.

\subsection{Errors of the agent, and what caught them}
The agent made errors.
Table~\ref{tab:agenterrors} lists the main ones in the record.
Most were plausible-looking code that passed its local tests and was caught only by a global physical check (gauge independence, pole cancellation) or by an independent implementation.

\begin{table}[t]
\centering
\footnotesize
\caption{The main errors introduced by the agent, from the session transcripts, the commit history and the validation log. Errors inside external tools (\diagen's vertex rule, \amflow's solver at $\eta=\infty$) are not included.}
\label{tab:agenterrors}
\begin{tabular}{p{5.0cm}p{4.2cm}p{4.4cm}}
\toprule
error & caught by & consequence\\
\midrule
a line break in new Mathematica code ended an assignment early and dropped the angular logarithm of $\Gamma_0$ & one-loop pole test: residual single pole $31.88$ & corrected, 70-digit unit test of the operator\\
one-loop trace path projected scalar products outside the Levi-Civita tensors to four dimensions & one-loop gauge comparison: finite difference $25.46-1.55\,i$ & two-loop Kreimer engine used at one loop\\
a zero rule tested the wrong spin line and discarded 1\,249 diagrams in one $\xi\ne1$ run, 856 of them nonzero & the agent's independent graph-based count & affected runs recomputed, production uses no zero rules (our requirement)\\
the merge of master files kept values from a failed run, the rerun dropped out of the queue twice & residual poles, per-diagram class test & rerun, provenance check after every failed run\\
a noise cut-off applied to the master coefficients when re-summing the bare amplitude & wrong $\epsilon^{-4}$ coefficient & full-precision bare sum\\
$W$ decoupling missing in $\I^{(0,2)}_\bos$ & residual $\epsilon^{-2}$, $\epsilon^{-1}$ poles & $\delta_W$ derived and checked with \feynarts\\
\texttt{xargs} without \texttt{-r} ran a script without argument, which deleted a working directory and fed an empty master list to the next stage for 40~s & the agent's monitoring & basis rebuilt byte-identically, no tables affected, guards in all per-family scripts\\
the tadpole counterterm removed from the scalar counterterms & RG test of the two-loop $W$, $Z$ mass counterterms & reverted, tadpoles kept (our rule)\\
\form{} traces of $\gamma$-free strings set to $1$ instead of ${\rm Tr}\,1$ & Higgs gauge relation of UV poles, RG test & corrected trace procedure\\
a replacement differential-equation solver gave wrong masters with full precision tags & a master of order $10^{80}$ & discarded, \amflow{} only (our rule)\\
an orphaned \form{} process survived its time limit & process monitoring & stopped by us\\
\bottomrule
\end{tabular}
\end{table}

Other agent errors in the record did not affect any final number: a sign-flip post-processing that masked a vertex-rule bug of \diagen, a pilot job that wrote through a symbolic link into production symmetry files, a watcher that counted failed merges as done, a bundle script that ignored its job list, two \form{} declaration errors, a collinear kernel with $x$ instead of $1-x$, and reading the complex interference as its real part.
Each was found by the agent itself or by a later check before a result was reported.

Besides outright errors, the agent sometimes chose debugging strategies that were valid in principle but very expensive, or that did not address the cause.
Two examples:
\begin{itemize}
\item when the basis search failed at a numerical point in four families (Sec.~\ref{sec:reduction}), the agent's first route was to start full symbolic IBP reductions of these two-loop families.
We instead had only the basis search rerun with all scales free, and
\item to obtain a $d$-factorizing basis, the agent searched for linear combinations of master integrals, instead of letting the reduction program choose the basis from the outset.
\end{itemize}
Neither route would have produced a wrong result.
But each could have consumed days of computing time without resolving the problem.
Finding the shorter route required detailed knowledge of the tools.
We stopped such routes at the next report, which is one more reason for small authorized steps.
Further examples from the session record:
\begin{itemize}
\item in the fermionic $\gamma_5$ study the agent first leaned towards the reading point of Ref.~\cite{Armadillo:2026fer}, because it reproduced that result, and predicted that the photon gauge parameter would expose the difference. Its Ward-identity and massive-photon tests, the collinear reconstruction and the BMHV calculation then established the opposite, while the gauge-parameter test it had proposed turned out to be blind to the effect (Sec.~\ref{sec:fermionic}), and
\item the agent classified diagrams by rules on the spin-line indices. On our request it audited 4\,954 diagrams individually (the 4\,494 two-loop diagrams of classes A and B and 460 one-loop diagrams with closed fermion loops) and found no mismatch.
\end{itemize}

Not every error lay with the agent.
The \amflow{} solver problem lay inside an external tool, and the failure of the basis search at a numerical slice follows from the reduction set-up of Sec.~\ref{sec:reduction}.
We located and fixed them, and the agent then built the rerun and audit machinery around the fixes.

\subsection{Assessment}
In our experience the following practices were the most important.
\begin{itemize}
\item \emph{Global tests that cannot be tuned.} The pole cancellation of the complete amplitude and gauge independence have no free parameter.
An error in any pole term shows up there, and it cannot be removed by adjusting a tolerance, because the tolerances were fixed in advance.
\item \emph{Small authorized steps.} Each gate ended with a report we could check, before more code was built on it.
\item \emph{Expert intervention at tool boundaries.} The agent was effective in the chain's own code and in diagnosis, but the decisive fixes at the master-basis search with \kira, which the agent was not allowed to inspect, and inside \amflow's solver came from us.
\item \emph{A written record.} Handoffs and status reports made the work resumable and reviewable, and allowed the agent's claims to be checked against files.
\end{itemize}
We think these practices carry over to other multiloop calculations done with LLM agents.
The result of this paper rests on the tests of Sec.~\ref{sec:checks}.

\section{Conclusions}
\label{sec:conclusions}

In this article we presented the two-loop bosonic EW virtual corrections to $u\bar u\to\mu^+\mu^-$, with the full muon mass, in the CMS with an $\msbar$ charge.
All poles cancel between the bare diagrams, the second-order bosonic counterterms and the bosonic part of the IR subtraction, to a relative precision of $2.1\times10^{-8}$ or better.
In addition, we computed the square of the IR-subtracted one-loop amplitude by a form-factor decomposition, checked its independence of the photon gauge parameter, and combined it with the two-loop interference into the bosonic double-virtual hard function, $H^{(2)}_\bos=879\,221.97$ in units of $\alpha^4$ at the benchmark point.

In the Kreimer scheme, moving the $\gamma_5$ reading point along the open quark and muon lines leaves the amplitude unchanged exactly, so that the bosonic class does not depend on the choice of the reading point.
Furthermore, we recomputed the fermionic class with the same chain.
In closed fermion triangles of the third generation with an internal photon the reading point matters:
a reading next to the photon breaks the photon Ward identity at ${\cal O}(\epsilon)$, which the collinear region of the photon turns into a finite term.
A collinear reconstruction reproduces the two-loop shift to $10^{-10}$, and a massive internal photon removes it.
A calculation of these triangles in the BMHV scheme, which has no reading point, reproduces our default to $3\times10^{-13}$.
All readings that keep the Ward identity agree to $4\times10^{-15}$, and our default is one of them.
The photon-adjacent reading shifts the interference by $+311.24-145.75\,i$ and reproduces the remaining difference from Ref.~\cite{Armadillo:2026fer} to $1.6\times10^{-6}$ of the total.
With the consistent reading, the complete double-virtual hard function at the benchmark point is $H^{(2)}=879\,221.97-1\,047\,407.54=-168\,185.57$, with a numerical uncertainty below $5\times10^{-3}$, where the bosonic and fermionic classes largely cancel.
This value refers to the $\msbar$ charge at $\mu_R=M_Z$ (Sec.~\ref{sec:uv}), the scheme also used in Ref.~\cite{Armadillo:2026fer}.

We validated the calculation in layers, from exact tree-level gauge independence and one-loop gauge independence at seven gauges through ${\cal O}(\epsilon^2)$, over gauge-independent and renormalization-group checks of the two-loop counterterms, to the cancellation of all poles and soft-photon factorization diagram by diagram.
As an external benchmark, the same chain, run without the agent, reproduces a published two-loop $t\bar tW$ amplitude to at least 13 digits.

The ingredients that are not specific to this process can be reused for other $2\to2$ processes, e.g.\ the bosonic two-loop counterterms in the CMS, the two-loop on-shell WF constants of a massive lepton, and the $W$-decoupling term of the IR operator.

Most of the implementation and running was done by an LLM coding agent, while the strategy came from us and the algebra and numerics were done by deterministic programs.
Staged authorization, acceptance criteria fixed in advance and expert intervention at the boundaries of the external tools kept the errors of the agent visible and correctable.

Several extensions are left for future work, namely the gauge independence of the finite two-loop remainder at a second gauge, the presentation of the IR-scale dependence, for which results at $\mu_{\rm IR}=\sqrt s$ exist, the conversion of the hard function to the $\alpha(0)$, running $\alpha(M_Z)=\alpha(0)/(1-\Delta\alpha)$ and $G_\mu$ schemes, which needs the genuine two-loop charge shifts and, for $G_\mu$, the two-loop $\Delta r$, a scan of the phase space, e.g.\ by transporting the masters from point to point with series solutions of their differential equations~\cite{Dubovyk:2022frj}, as done for the two-loop amplitudes of Higgs production with a jet~\cite{Bonciani:2022jmb}, and the combination with the real-virtual and double-real contributions, e.g.\ with $q_T$ subtraction~\cite{Catani:2007vq,Catani:2013tia,Buonocore:2019puv,Grazzini:2017mhc}.

\section*{Data availability}
The numerical results of this article are given in the tables of Secs.~\ref{sec:results}--\ref{sec:fermionic} and in App.~\ref{app:ct}.
Machine-readable versions of these results, the counterterms at all computed orders in $\epsilon$ and with all digits, the IR operators of Sec.~\ref{sec:ir} and the reading-point shifts of Sec.~\ref{sec:fermionic} are provided as ancillary files with the arXiv version of this article.
Further data are available from the author upon reasonable request.
The diagram generator \diagen{} is publicly available~\cite{DiaGen}.

\acknowledgments
Most of the code and runs of this calculation were produced with the LLM coding agent Claude (Anthropic), as described in Sec.~\ref{sec:llm}. We take full responsibility for the result.
The diagrams of Fig.~\ref{fig:diagrams} were drawn with {\sc TikZ-Feynman}~\cite{Ellis:2016jkw}.
This work has been supported in part by the Deutsche Forschungsgemeinschaft (DFG, German Research Foundation) Projektnummer 417533893/GRK2575 ``Rethinking Quantum Field Theory'' and by the European Union through the European Research Council under grant ERC Advanced Grant 101097219 (GraWFTy).
Views and opinions expressed are however those of the author only and do not necessarily reflect those of the European Union or the European Research Council Executive Agency. Neither the European Union nor the granting authority can be held responsible for them.

\appendix
\section{Numerical values of the counterterms}
\label{app:ct}

Tables~\ref{tab:ct1} and \ref{tab:ct2} give the bosonic counterterms at the benchmark point in the 't~Hooft--Feynman gauge.
Units: $e=1$, masses in units of the complex $\mu_Z^2$, one factor $(4\pi)^{-2+\epsilon}$ per loop included, $S_\epsilon$ kept.
The external-WF constants contain IR poles.

\begin{table}[h]
\centering
\footnotesize
\caption{Bosonic one-loop counterterms through ${\cal O}(\epsilon^2)$, which is needed because they multiply IR-divergent one-loop amplitudes. For each counterterm the first row is the real and the second the imaginary part ($\delta Z_{e,b}$ is real). The pole of $\delta Z_{e,b}$ is $b_{0,b}/(32\pi^2)$ with $b_{0,b}=-7$. The tadpole counterterm $\delta t_b=-T_b$ of Eq.~\eqref{eq:tadpole} is given in units of $(\mu_Z^2)^{3/2}$.}
\label{tab:ct1}
\begin{tabular}{lrrrr}
\toprule
 & $\epsilon^{-1}$ & $\epsilon^{0}$ & $\epsilon^{1}$ & $\epsilon^{2}$\\
\midrule
$\delta Z_{e,b}$ & $-0.022164009$ & $-0.043304231$ & $-0.042304089$ & $-0.027551364$\\
$\delta\mu^2_{Z,b}$ & $-0.064553800$ & $-0.20451273$ & $-0.34767212$ & $-0.41202555$\\
  & $-6.0340235\times10^{-4}\,i$ & $-0.0040898969\,i$ & $-0.0092191428\,i$ & $-0.013655523\,i$\\
$\delta\mu^2_{W,b}$ & $-0.085670259$ & $-0.25908671$ & $-0.51148454$ & $-0.83477199$\\
  & $-5.8981937\times10^{-4}\,i$ & $-0.0043812330\,i$ & $-0.010362311\,i$ & $-0.017893619\,i$\\
$\delta\mu^2_{H,b}$ & $0.35933880$ & $0.67852700$ & $0.99803178$ & $0.99657915$\\
  & $+0.013049260\,i$ & $+0.029610878\,i$ & $+0.047464208\,i$ & $+0.052731289\,i$\\
$\delta m_{\mu,b}$ & $-6.3773084\times10^{-7}$ & $-3.2640812\times10^{-4}$ & $-0.0031029936$ & $-0.018366285$\\
  & $+7.1357292\times10^{-8}\,i$ & $-3.7381291\times10^{-6}\,i$ & $-4.1063831\times10^{-5}\,i$ & $-2.4933195\times10^{-4}\,i$\\
$\delta t_b$ & $-0.10930776$ & $-0.27320473$ & $-0.47947365$ & $-0.61867644$\\
  & $-0.0030135366\,i$ & $-0.0092732228\,i$ & $-0.018046438\,i$ & $-0.025896352\,i$\\
$\delta Z_{u_L,b}$ & $-0.018721814$ & $-0.030790257$ & $-0.033799042$ & $-0.014859540$\\
  & $-1.0584408\times10^{-4}\,i$ & $-6.6355667\times10^{-4}\,i$ & $-9.9509229\times10^{-4}\,i$ & $-9.6622884\times10^{-4}\,i$\\
$\delta Z_{u_R,b}$ & $-8.0713789\times10^{-4}$ & $-0.0011732635$ & $-0.0012135991$ & $-3.7891455\times10^{-4}$\\
  & $+5.1744663\times10^{-6}\,i$ & $-1.4560048\times10^{-5}\,i$ & $-2.4314063\times10^{-5}\,i$ & $-3.0772385\times10^{-5}\,i$\\
$\delta Z_{\mu_L,b}$ & $-0.036012259$ & $-0.34760916$ & $-2.7639169$ & $-1.5918409\times10^{1}$\\
  & $-1.0325723\times10^{-4}\,i$ & $-6.1309196\times10^{-4}\,i$ & $-9.2332286\times10^{-4}\,i$ & $-8.9479533\times10^{-4}\,i$\\
$\delta Z_{\mu_R,b}$ & $-0.020813807$ & $-0.32194014$ & $-2.7354150$ & $-1.5905203\times10^{1}$\\
  & $+1.1641790\times10^{-5}\,i$ & $-3.2763079\times10^{-5}\,i$ & $-5.4713074\times10^{-5}\,i$ & $-6.9247451\times10^{-5}\,i$\\
\bottomrule
\end{tabular}
\end{table}

\begin{table}[h]
\centering
\footnotesize
\caption{Bosonic two-loop counterterms: $\msbar$ charge, $W$ and $Z$ mass counterterms in the CMS, and external-WF constants, the latter defined through $\sqrt Z=1+\tfrac12\delta Z^{(1)}+\tfrac12\delta Z^{(2)}$ and containing IR poles. For each counterterm the first row is the real and the second the imaginary part. The $\epsilon^{-2}$ pole of $\delta Z^{(2)}_{e,b}$ is $\tfrac38b_{0,b}^2/(16\pi^2)^2$. There are no $\epsilon^{-3}$ or $\epsilon^{-4}$ poles.}
\label{tab:ct2}
\begin{tabular}{lrrr}
\toprule
 & $\epsilon^{-2}$ & $\epsilon^{-1}$ & $\epsilon^{0}$\\
\midrule
$\delta Z^{(2)}_{e,b}$ & $7.3686494\times10^{-4}$ & $1.0180258\times10^{-3}$ & $-1.6477142\times10^{-3}$\\
  & $0$ & $-9.3561189\times10^{-6}\,i$ & $-3.6560131\times10^{-5}\,i$\\
$\delta\mu^{2\,(2)}_{Z,b}$ & $0.012627729$ & $0.065140862$ & $0.22299390$\\
  & $+1.5187922\times10^{-4}\,i$ & $+1.3484286\times10^{-3}\,i$ & $+5.7423783\times10^{-3}\,i$\\
$\delta\mu^{2\,(2)}_{W,b}$ & $0.013678963$ & $0.068821249$ & $0.23041952$\\
  & $+1.5883364\times10^{-4}\,i$ & $+1.4271217\times10^{-3}\,i$ & $+5.9522833\times10^{-3}\,i$\\
$\delta Z^{(2)}_{u_L,b}$ & $3.1621079\times10^{-3}$ & $0.011117526$ & $0.034555093$\\
  & $+3.2162834\times10^{-5}\,i$ & $+2.5184641\times10^{-4}\,i$ & $+8.5348205\times10^{-4}\,i$\\
$\delta Z^{(2)}_{u_R,b}$ & $-5.8224323\times10^{-5}$ & $-4.6020594\times10^{-4}$ & $-1.9779569\times10^{-3}$\\
  & $+1.1966691\times10^{-8}\,i$ & $-3.4079134\times10^{-6}\,i$ & $-2.5255185\times10^{-5}\,i$\\
$\delta Z^{(2)}_{\mu_L,b}$ & $3.3294077\times10^{-3}$ & $0.016594416$ & $0.10716504$\\
  & $+3.3038348\times10^{-5}\,i$ & $+2.5090178\times10^{-4}\,i$ & $+6.8313340\times10^{-4}\,i$\\
$\delta Z^{(2)}_{\mu_R,b}$ & $-2.3066401\times10^{-5}$ & $2.0627031\times10^{-3}$ & $0.043637341$\\
  & $-8.9492140\times10^{-8}\,i$ & $-3.1120418\times10^{-5}\,i$ & $-4.8373263\times10^{-4}\,i$\\
\bottomrule
\end{tabular}
\end{table}

\bibliographystyle{JHEP}
\bibliography{bib}

\end{document}